\documentclass[trackchanges]{aastex701}
\usepackage{amsmath}
\usepackage{subcaption}
\usepackage{hyperref}
\begin{document}

\title{Joint Prediction of H$\alpha$ Line Emission and Continuum Maps for the Nancy Grace Roman Space Telescope via Conditional Generative Adversarial Networks}

\author[orcid=0000-0002-3724-7694,gname=Bharath,sname=Nagam]{Bharath Chowdhary Nagam}
\affiliation{Minnesota Institute for Astrophysics, University of Minnesota, 116 Church St SE, Minneapolis, MN 55455, USA}
\email[show]{bnagam@umn.edu}

\author[orcid=0000-0002-6016-300X,gname=Kameswara Bharadwaj,sname=Mantha]{Kameswara Bharadwaj Mantha}
\affiliation{School of Science \& Engineering, Department of Physics and Astronomy, University of Missouri-Kansas City, 5110 Rockhill Road, Kansas City, MO 64110, USA}
\affiliation{Missouri Institute for Defense \& Energy, University of Missouri-Kansas City, 5110 Rockhill Road, Kansas City, MO 64110, USA}
\email{}

\author[orcid=0000-0001-5610-4405,gname=Hasti,sname=Khoraminezhad]{Hasti Khoraminezhad}
\affiliation{Institute for Multi-messenger Astrophysics and Cosmology, Department of Physics, Missouri University of Science and Technology, 1315 N Pine Street, Rolla, MO 65409, USA}
\affiliation{Department of Physics, Southern Methodist University, Dallas, TX 75205, USA}
\email{}

\author[orcid=0000-0001-7120-2433,gname=Aimee,sname=Schechter]{Aimee Schechter}
\affiliation{Minnesota Institute for Astrophysics, University of Minnesota, 116 Church St SE, Minneapolis, MN 55455, USA}
\email{}

\author[orcid=0000-0002-9136-8876,gname=Claudia,sname=Scarlata]{Claudia Scarlata}
\affiliation{Minnesota Institute for Astrophysics, University of Minnesota, 116 Church St SE, Minneapolis, MN 55455, USA}
\email{}

\author[orcid=0000-0002-6186-5476,gname=Shun,sname=Saito]{Shun Saito}
\affiliation{Institute for Multi-messenger Astrophysics and Cosmology, Department of Physics, Missouri University of Science and Technology, 1315 N Pine Street, Rolla, MO 65409, USA}
\affiliation{Kavli Institute for the Physics and Mathematics of the Universe (WPI), The University of Tokyo Institutes for Advanced Study (UTIAS), The University of Tokyo, Chiba 277-8583, Japan}
\email{}

\author[orcid=0000-0002-4749-2984,gname=Yun,sname=Wang]{Yun Wang}
\affiliation{IPAC, California Institute of Technology, Mail Code 314-6, 1200 E. California Blvd., Pasadena, CA 91125, USA}
\email{}

\collaboration{all}{The Roman Galaxy Redshift Survey Project Infrastructure Team}

\begin{abstract}
Simulating galaxy images and spectra for upcoming slitless spectroscopic surveys, such as the Nancy Grace Roman Space Telescope, require realistic galaxy morphologies to accurately model how the spatial distribution of emission affects observed grism spectra. However hydrodynamical simulations are too computationally expensive to generate such morphologies in large numbers. We present a deep generative model that produces realistic galaxy H$\alpha$ emission line and continuum morphologies conditioned on four physical parameters: redshift, stellar mass, star-formation rate (SFR), and H$\alpha$ luminosity. Our main model is a conditional Denoising Diffusion Generative Adversarial Network (DDGAN), trained on 60{,}305 galaxies from the IllustrisTNG (\texttt{TNG50}) simulation, and we compare it with a conditional Wasserstein GAN (WGAN), a single-step baseline without diffusion, trained on the same data and parameters. Because H$\alpha$ emission maps are sparse, we generate the H$\alpha$ map and the stellar continuum together as a two-channel $256\times256$ pixel image, which stabilises training, and ensures that the generated H$\alpha$ morphology is consistent with the continuum morphology probed by broad-band imaging surveys. The models reproduce realistic morphological features of simulated galaxies, ranging from compact low-SFR systems to extended, clumpy star-forming discs with H$\alpha$ emission confined to the stellar body, and produce a diverse set of galaxies for any given parameters. We show that the generated images are also quantitatively consistent with the simulation, with a regression network trained on \texttt{TNG50} images recovering the input stellar mass, SFR, and H$\alpha$ luminosity from DDGAN images. 
Additionally, their non-parametric morphologies match those of \texttt{TNG50} once Roman-like observing conditions are applied. We also show that these detailed morphologies change the shape of emission lines in simulated Roman grism spectra compared with a smooth S\'ersic profile. The DDGAN outperforms the WGAN, showing that the diffusion process improves the generated morphologies, and therefore provides a fast alternative to hydrodynamical simulations. \end{abstract}


\section{Introduction}

Understanding the physical processes that govern galaxy evolution across cosmic time 
remains one of the central challenges in modern astrophysics 
\citep{somerville2015physical, naab2017theoretical}. Star formation serves as a 
fundamental driver of this evolution, regulating the growth of stellar mass, the 
chemical enrichment of the interstellar medium, and the transition  
of galaxies from gas-rich, actively star-forming systems to quiescent, passively 
evolving populations \citep{bell2012turns, Schawinski_Kevin_2014}. Characterizing 
not only the integrated star formation rates but also the spatial distribution of 
star formation within galaxies is essential for constraining theoretical models of 
galaxy formation \citep{kennicutt2012} and understanding how galaxies acquire their 
observed properties, including their stellar masses, morphologies, chemical abundances, 
and kinematic structures \citep{Sanchez2012, Cano-Díaz_2016}.

Among the available star formation diagnostics, the H$\alpha$ recombination line at 
6563~\AA\ has emerged as one of the most direct tracers of instantaneous star formation 
\citep{kennicutt1998global, calzetti2013star}, tracing activity on $\sim$10~Myr 
timescales tied to the ionizing output of short-lived massive O and B stars 
\citep{osterbrock2006astrophysics, kennicutt2012}. Critically, spatially-resolved 
H$\alpha$ observations reveal information inaccessible through integrated measurements: 
the morphology of H$\alpha$ emission encodes star formation patterns, triggered 
mechanisms such as spiral density waves and galaxy interactions, environmental effects 
including ram-pressure stripping and tidal perturbations, and the relationship between 
gas dynamics and stellar feedback \citep{Kennicutt_2008, sanchez2012califa, 
Fossati_2016}. H$\alpha$ emission in typical star-forming 
galaxies is inherently sparse: star formation is concentrated in discrete HII regions, 
knots, and spiral arms, resulting in images where the majority of pixels contain little 
to no H$\alpha$ emission above the noise level \citep{Kennicutt_2008, sanchez2012califa}, 
posing particular challenges for generative modeling approaches that must learn to 
reproduce realistic spatial distributions of emission from data dominated by 
zero-valued or low signal-to-noise pixels. A further complication 
arises from dust attenuation, which can suppress H$\alpha$ emission 
in dusty star-forming regions, introducing spatial variations in the observed 
emission morphology that are not straightforwardly related to the intrinsic star 
formation distribution \citep{calzetti2000dust}. 

A particularly important application driving the need for realistic 
H$\alpha$ morphology simulations is slitless spectroscopy, as employed by space-based 
grism surveys such as 3D-HST \citep{brammer20123d, momcheva20163d}, WISP \citep{baronchelli2020identification}, the 
Euclid \citep{laureijs2010euclid} and the Nancy Grace Roman Space Telescope  \citep{Wang_2022} missions. In slitless 
spectroscopy, the spectral resolution of an observed emission line is not solely 
determined by the instrument but is convolved with the spatial extent of the source 
along the dispersion direction, meaning that the effective spectral resolution depends 
directly on the morphology of the galaxy \citep{malumuth2003removing, pirzkal2004grapes}. As a result, 
an extended or clumpy H$\alpha$ emitter will produce a spectrally broadened and 
morphologically distorted grism image compared to a compact source of identical 
luminosity, making it difficult to accurately model grism observations without 
a realistic representation of the underlying emission line morphology \citep{kummel2009slitless, momcheva20163d}. 
Critically, the simple smooth S\'{e}rsic profiles that have 
conventionally been used to simulate galaxy morphologies in grism survey pipelines 
\citep{bretonniere2022euclid} fail to capture the clumpy, asymmetric, and multi-component structure 
of real H$\alpha$ emission possibly leading to systematic errors in emission line flux 
measurements, redshift determinations, and contamination estimates \citep{troxel_roman}. 
Realistic simulations of slitless spectroscopic observations therefore 
require morphological models that reproduce the full diversity of H$\alpha$ 
emission distributions observed across the galaxy population, motivating the 
development of generative approaches capable of producing physically plausible 
emission line morphologies conditioned on galaxy physical properties. Existing hydrodynamical simulations alone are not enough for this.
\texttt{TNG50} resolves H$\alpha$ morphologies, but its small volume contains a limited
number of galaxies, with few examples of rare systems such as massive, highly
star-forming galaxies. Survey-scale mocks need far more distinct
galaxies than this, and reusing the same simulated galaxies would introduce
artificial correlations. A conditional generative model offers a partial solution, as it can draw
many different morphologies for a given set of physical properties,
although these remain limited to the range and diversity of the
training simulation and to the parameters it is conditioned on.

Given the computational expense of hydrodynamical simulations, with individual 
high-resolution runs requiring millions of CPU hours and large-scale volumes demanding 
supercomputing access \citep{vogelsberger2020cosmological}, alternative approaches 
for generating synthetic galaxy observations are highly desirable. The exponential 
growth of astronomical data from wide-field surveys has driven the rapid adoption of 
machine learning techniques across diverse applications in astronomy 
\citep{ball2010data}, with deep convolutional neural networks achieving human-level 
galaxy morphology classification \citep{dieleman2015rotation} and neural 
network-based photometric redshift estimation providing competitive alternatives 
to template-fitting approaches for millions of galaxies 
\citep{collister2004annz, sadeh2016annz2}. Beyond classification and regression 
tasks, generative modeling has recently emerged as a powerful tool for synthesizing 
realistic galaxy images, with early work demonstrating that Generative Adversarial Networks (GANs) could recover 
features in degraded galaxy images beyond conventional deconvolution limits 
\citep{schawinski2017generative}, and subsequent studies exploring conditional GANs 
and diffusion-based probabilistic models for generating synthetic galaxy populations 
\citep{lanusse2021deep, smith2022}.

In this work, we present a deep generative modeling approach to synthesize realistic 
galaxy H$\alpha$ emission line and continuum morphologies. Our main model is a conditional Denoising Diffusion Generative Adversarial
Network (DDGAN; \citealp{xiao2021tackling}), which we compare with a
Wasserstein GAN (WGAN; \citealp{arjovsky2017wasserstein}) trained on the same
data, to test whether the diffusion process improves the generated
morphologies. Both jointly predict the H$\alpha$ emission map and the
corresponding continuum at the H$\alpha$ wavelength. Our models are conditioned on four key physical parameters: redshift, 
stellar mass ($\log M_\star$), star formation rate (SFR), and H$\alpha$ luminosity 
($\log L_{\mathrm{H}\alpha}$). A critical challenge in modeling H$\alpha$ morphologies 
is the sparsity of emission in observed images, which are dominated by zero-valued 
pixels. We address this by implementing a multi-channel architecture that 
simultaneously generates both the H$\alpha$ emission line map and the continuum, 
rather than the emission line alone. This generative modeling approach provides a 
computationally efficient alternative to expensive hydrodynamical simulations for 
producing realistic galaxy morphologies, enabling rapid exploration of the galaxy 
parameter space at a fraction of the computational cost.  The trained model
generates one two-channel $256\times256$ image in $\sim$0.16\,s on a single
laptop GPU, or $\sim 2.2\times10^{4}$ images per hour
(Section~\ref{subsec:efficiency}).

The rest of this paper is organized as follows. In Section~\ref{sec:methodology}, we 
describe the \texttt{TNG50} simulations, stellar population synthesis and spectral datacubes 
used to build the training set, followed by the data preparation and the DDGAN and 
WGAN frameworks. In Section~\ref{sec:results}, we present the generated H$\alpha$ 
and continuum morphologies, their diversity at fixed physical parameters, and the 
generation speed. In Section~\ref{sec:regression}, we validate the generated images 
quantitatively, using a regression network to recover the input physical parameters 
and non-parametric morphology statistics to compare them with \texttt{TNG50} galaxies, both 
before and after Roman-like mock observations, and we show how the generated 
morphologies change emission lines in simulated Roman grism spectra. Finally, we 
summarize our conclusions in Section~\ref{sec:conclusion}.

\section{Methodology}
\label{sec:methodology}
In this section, we primarily provide an overview on numerical methods used to construct our training sample, and then introduce our main framework.

\subsection{Hydrodynamical Simulations}
\label{sec:sims}

Our training data are constructed based on the IllustrisTNG cosmological hydrodynamical simulations, a state-of-the-art suite designed to model galaxy formation within a large-scale structure context \citep{Nelson_2018, Pillepich_2018a, Springel_2018, Naiman_2018, Marinacci_2018, Nelson_2019}. The simulations are carried out with the moving mesh code \texttt{Arepo} \citep{Springel_2010}, which combines adaptive resolution with a detailed treatment of baryonic physics, including star formation, chemical enrichment, stellar (supernova-driven) feedback, and black hole (active galactic nuclei, AGN) feedback \citep{Weinberger_2017, Pillepich_2018b}.

We specifically make use of the \texttt{TNG50-1} \citep{Nelson_2018, Pillepich_2018a} run which provides a high resolution view of galaxy formation within a smaller cosmological volume. The simulated box has a side length of $35\,h^{-1}\mathrm{Mpc}$ and contains $2160^3$ dark matter particles along with an equal number of baryonic resolution elements. The corresponding mass resolutions are $m_{\rm DM} \approx 4.5 \times 10^5\,M_\odot$ for dark matter and $m_{\rm gas} \approx 8.5 \times 10^4\,M_\odot$ for baryons. Simulation outputs are available over a wide redshift range ($z=0\!-\!20$). In this work we use a sequence of snapshots spanning $z \simeq 0.9 \!-\! 1.5$ (snapshots $40\!-\!53$, excluding snapshot 43 because of data-quality issues, i.e.\ 13 snapshots \footnote{Snapshot 43 ($z \simeq 1.30$) was excluded because the generated galaxy maps exhibited anomalous orientations and spurious parallel line-like features 
that were not observed in the other snapshots.}). This redshift interval is particularly relevant to the near infrared slitless spectroscopic observations planned for the Nancy Grace Roman Space Telescope, placing the redshifted H$\alpha$ emission line well within the wavelength coverage of its grism ($1.0\!-\!1.93\,\mu$m , \cite{Wang_2022}). Our training sample therefore focuses on a galaxy population directly relevant to Roman's spectroscopic observations. The simulation assumes a flat $\Lambda$CDM cosmology consistent with \cite{Planck15}. The adopted parameters are $H_0 = 67.74\,\, \mathrm{km\,s^{-1}\,Mpc^{-1}}$, $\Omega_b = 0.0486$, $\Omega_m = 0.3089$, $n_s = 0.9667$, and $\sigma_8 = 0.8159$. The effective number of neutrino species is fixed to $N_{\mathrm{eff}} = 3.046$ as used in IllustrisTNG simulations. 

\subsection{Stellar Population Synthesis}
\label{sec:sps}

The IllustrisTNG simulations do not directly provide nebular emission line luminosities, so an additional post-processing step is required to assign spectral properties to galaxies. To do this, we model the spectral energy distributions (SEDs) of galaxies using a stellar population synthesis (SPS) approach similar to that adopted in \cite{Osato_2023, Osato_2026}, based on the \texttt{P\'EGASE-3} code \citep{Fioc_2019} which self-consistently follows stellar evolution, chemical enrichment, nebular emission and dust attenuation over a broad wavelength range. Note that we ignore the contribution from AGNs just for simplicity.

The nebular emission is computed through the internal coupling of \texttt{P\'EGASE-3} to the photoionization code \texttt{CLOUDY} \citep{Ferland_2017}, linking emission-line strengths to the ionizing radiation produced by young stellar populations.
In our SPS setup, we adopt a Chabrier initial mass function \citep{Chabrier_2003} over the mass range $0.08\!-\!120\,M_\odot$, Padova stellar evolutionary tracks \citep{Bressan_1993,Fagotto_1994a,Fagotto_1994b,Fagotto_1994c,Girardi_1996}, and the \texttt{BaSeL 3.1} stellar spectral library including \texttt{Rauch} hot-star extensions \citep{Westera_2002, Rauch_2003}. Chemical enrichment is modeled using the stellar yield prescriptions of \cite{Portinari_1998} for massive stars and \cite{Marigo_2001} for low- and intermediate-mass stars. These ingredients allow us to consistently connect the stellar populations in the simulation to their predicted continuum and nebular spectral output.
To construct the spectral template library, we generated simple stellar population (SSP) models for a grid of initial metallicities $Z_{\rm ini} = (0.0, 0.0001, 0.0004, 0.004, 0.008, 0.02, 0.05, 0.1)$, covering the metallicity range available in the precomputed \texttt{CLOUDY} tables used by \texttt{P\'EGASE-3}. For each metallicity, spectra and emission-line intensities were output at $1\,\rm Myr$ intervals across the early stages of stellar evolution, producing a finely sampled lookup table in age and metallicity space. The resulting templates span the wavelength range $10\!-\!10^{4}\, \rm \AA$, with 2381 continuum wavelength bins and 401 nebular emission lines stored for each SSP realization. 

Since nebular emission lines are affected by dust within galaxies, dust attenuation must be taken into account when modeling observable line luminosities (e.g., \cite{Charlot_2000, Scarlata_2009, Salim_2020}). Although \texttt{TNG50} achieves relatively high spatial resolution, important small-scale dust structures, particularly those associated with stellar birth clouds, remain unresolved, requiring additional dust modeling \citep{Pillepich_2018a, Vogelsberger_2020}.

In our implementation, dust attenuation and emission were modeled using the built-in dust evolution framework of \texttt{P\'EGASE-3}, which distinguishes two main components. The first consists of star-forming clouds (birth clouds), where young stellar populations remain embedded in their parent molecular clouds for a finite period before the clouds disperse or the stars escape \citep{Charlot_2000}. Dust within these regions affects the emerging stellar radiation, For the birth-cloud modeling, we adopt the default \texttt{P\'EGASE-3} parameters: an initial embedded fraction of $\phi_0=1$, a cloud life time of $\theta=10\, \mathrm{Myr}$, and a power-law exponent of $\beta=1$. With these parameters the fraction of stars remain embedded in their birth cloud, decreases linearly with stellar age, reaching zero at $10\, \mathrm{Myr}$. This picture is supported by several observational studies showing the nebular emission associated with young star-forming regions generally experiences stronger dust attenuation than the integrated stellar continuum  (e.g., \cite{Calzetti_2007, Price_2014, Saito_2020}). Such differential attenuation is consistent with the presence of an additional dust component associated with the stellar birth clouds, in addition to the diffuse interstellar medium.

The second component is the diffuse interstellar medium (ISM), where dust distributed throughout the galaxy attenuates radiation from older stellar populations as well as radiation escaping the birth clouds. The effective attenuation depends on the relative spatial distribution of stars and dust, and \texttt{P\'EGASE-3} provides geometry-dependent prescriptions for spiral, spheroidal, and slab configurations \citep{Fioc_2019}.\\
In our implementation dust extinction and re-emission were enabled both within star-forming clouds and within the diffuse interstellar medium. We adopted the standard Zubko-Dwek-Arendt (ZDA) grain model provided with \texttt{P\'EGASE-3} and used the default ``basic'' dust evolution prescription. The model additionally includes stochastic grain heating and separate attenuation components for the star-forming cloud and diffuse interstellar medium (ISM) phases. Following \cite{Nelson_2018}, unresolved dust attenuation is expected to dominate over resolved large-scale dust effects, making this treatment appropriate for our galaxy-scale modeling.

Galaxy-level spectra and emission-line luminosities were then computed by summing the contributions from individual stellar particles in the IllustrisTNG snapshots. 
Each stellar particle was treated as a simple stellar population characterized by its formation age, metallicity, and initial stellar mass. 
For every particle, continuum and line luminosities per unit stellar mass were obtained through bi-linear interpolation within the precomputed \texttt{P\'EGASE-3} lookup tables in age-metallicity space. These luminosities were subsequently scaled by the particle's initial stellar mass, and the final galaxy spectrum was obtained by summing the contributions from all stellar particles associated with a given subhalo. This procedure effectively treats each stellar particle as a small isolated stellar population while preserving the full composite stellar population structure of the simulated galaxy.

\subsection{Galaxy Spectral Datacubes}
\label{sec:rubix}

To transform the particle-based galaxy outputs into spatially resolved mock observations, we generated synthetic IFU datacubes using the \texttt{RUBIX} pipeline \citep{Cakir_2024, Schaible_2025}. \texttt{RUBIX} is a \texttt{JAX}-based forward-modelling framework designed to construct mock IFU cubes from particle data while incorporating the main observational steps needed to map a simulated galaxy into an instrument-like data product \citep{jax2018github, Cakir_2024, Schaible_2025}.  Its workflow includes galaxy rotation, spaxel assignment, spectral lookup, mass scaling, Doppler shifting and wavelength resampling. The modular design of \texttt{RUBIX} also makes it well suited for large-scale production runs and GPU-accelerated execution.\\

In our implementation, the input stellar particles were taken from \texttt{TNG50-1} cutouts obtained through the \texttt{Illustris API} (see Sec.~\ref{sec:sims}). For each galaxy, we used the stellar particle coordinates, velocities, metallicities, formation times, and initial masses. The stellar spectra assigned to these particles were not drawn from the default \texttt{RUBIX} template library, instead, we supplied custom \texttt{HDF5} templates constructed from the \texttt{P\'EGASE-3} models described in Sec.~\ref{sec:sps}. In this way, the spectral content of the datacubes remained fully consistent with the stellar population synthesis framework adopted for both the nebular emission and the stellar continuum. Each stellar particle was treated as a simple stellar population and assigned a spectrum according to its age and metallicity. In practice, we first converted the downloaded galaxy cutouts into the \texttt{RUBIX} format and then recalculated stellar ages from the particle formation scale factors using the adopted cosmology (see Sec.~\ref{sec:sims}). After this, the particles were rotated into the randomly chosen viewing geometry and projected onto the spatial grid of the mock instrument. Spectra were then selected from the precomputed \texttt{P\'EGASE-3}-based template library, scaled by stellar mass, Doppler-shifted according to the line-of-sight velocity of each particle, and resampled onto the instrument wavelength grid before being accumulated into the final cube. This procedure follows the general forward-modelling logic of \texttt{RUBIX}, in which particle properties are translated step by step into an observed spectral cube. In our setup, we adopted a field of view of $2.56\, \mathrm{arcsec}$, a spatial sampling of $0.01\, \mathrm{arcsec}$, a wavelength range of $6000\!-\!53000\,\mathrm{\AA}$ and a spectral resolution element of $1\,\mathrm{\AA}$. Note that these angular and spectral resolution are much better than the actual Roman's grism, and thus H$\alpha$ and [N II] lines are well resolved.
The cube was sampled onto a $256 \times 256$ spaxel grid. This field of view is large enough to contain essentially the full spatial extent of the H$\alpha$ emission and stellar continuum of the galaxies in our sample. The galaxy redshift was assigned according to the parent simulation snapshot, spanning the range covered by snapshots $40\!-\!53$ in our sample. To generate the emission-line and continuum datacubes separately, we constructed two distinct sets of \texttt{P\'EGASE-3}-based spectral templates: one containing only nebular emission lines, with no continuum contribution, and another containing  only the stellar continuum, with the emission lines excluded. Each template set was then processed independently through \texttt{RUBIX} to produce the corresponding spectral datacubes. This yielded two internally consistent spectral products for each galaxy: one tracing the spatial distribution of H$\alpha$-emitting star-forming regions, and another tracing the underlying stellar light. These datacubes form the basis for the image products used in the machine-learning pipeline described below.

\subsection{Preparation of Data}
  \label{subsec:data}

  The training images are derived from the \texttt{RUBIX} datacubes described in Sec.~\ref{sec:rubix}. For each galaxy, we extract a spectral window around the redshifted H$\alpha$ line from the emission-line cube and integrate over it to obtain the H$\alpha$ emission map. The window is wide enough to enclose the full line profile, including Doppler shifts and broadening so that no line flux is lost. The stellar continuum map is obtained from the continuum cube over the same wavelength window, giving two $256 \times 256$ pixel maps per galaxy. From the parent sample of 101{,}157 galaxies, we retain only those with $\mathrm{SFR} > 0.1\,M_\odot\,\mathrm{yr}^{-1}$ and more than 20 non-zero pixels in the H$\alpha$ map, which removes galaxies with negligible H$\alpha$ emission and leaves a final sample of 60{,}305 galaxies. The excluded galaxies have low H$\alpha$ luminosities, with 99\% of them below $\log(L_{\mathrm{H}\alpha}/L_\odot) = 7.24$.

Each training sample is thus a two-channel image of shape $(2, 256, 256)$, paired with four physical galaxy properties. The first channel contains the H$\alpha$ emission line map and the second contains the stellar continuum at the H$\alpha$ wavelength. Including both channels together prevents the sparsity problems that arise when modelling the emission line alone, as the continuum provides additional spatial structure that helps stabilise the model during training. The models are trained on noiseless images without any instrumental effects such as PSF convolution or detector noise. This keeps the generated morphologies independent of any particular instrument, so that observational effects can be applied afterwards for a given survey, as we do for Roman in Section~\ref{subsec:statmorph_roman}. Each galaxy is described by four parameters: redshift $z$, stellar mass $\log M_\star$, star-formation rate (SFR), and H$\alpha$ luminosity $\log L_{\mathrm{H}\alpha}$. For the DDGAN, SFR is first log$_{10}$-transformed, since it spans more than three orders of magnitude and most galaxies would otherwise be compressed into a small part of the range, and all four parameters are then scaled to $[0, 1]$ using a min--max normalisation computed over the training set; the WGAN uses a different scaling, described in Sec.~\ref{subsec:wgan_conditioning}. 

\subsection{Generative Models}
\label{sec:models}
\label{subsec:ddgan}
\label{subsec:wgan}

We train two conditional generative models on the same data (Sec.~\ref{subsec:data}). Both map a latent noise vector $\mathbf{z} \sim \mathcal{N}(\mathbf{0}, \mathbf{I}_{n_z})$, whose $n_z$ components are independent with zero mean and unit variance ($\mathbf{I}_{n_z}$ is the $n_z \times n_z$ identity covariance matrix), and the physical parameters $\mathbf{c} = [z,\,\log M_\star,\,\mathrm{SFR},\,\log L_{\mathrm{H}\alpha}]$ to a two-channel $(2, 256, 256)$ image; $\mathbf{z}$ introduces diversity among galaxies with the same $\mathbf{c}$. Both consist of a generator $G_\theta$ and a discriminator $D_\phi$, trained by alternating updates. Their hyperparameters are listed in Table~\ref{tab:hyperparams}.

Our main model is the Denoising Diffusion GAN (DDGAN, \citealt{xiao2021tackling}), which replaces the denoising step of a diffusion model with an adversarially trained generator. This allows very few diffusion timesteps ($T = 4$) while maintaining high sample quality, making generation orders of magnitude faster than standard diffusion models. As a non-diffusion baseline we train a Wasserstein GAN (WGAN, \citealt{arjovsky2017wasserstein}), whose generator produces a clean image in a single step. Its discriminator, called the critic, estimates the Wasserstein-1 (Earth Mover's) distance between the real and generated image distributions, which gives a smoother training signal and makes the model less prone to mode collapse than a standard GAN. We train both models to test whether the diffusion process is needed. The
WGAN is the simplest and fastest choice, since it generates an image in a
single step, while the DDGAN needs $T = 4$ steps but is expected to capture
the conditioning and the fine structure of the H$\alpha$ emission better.
Comparing the two therefore shows whether the extra steps improve the
generated galaxies enough to justify their cost. As we show in
Section~\ref{subsec:efficiency}, the DDGAN remains fast ($\sim$0.16\,s per
image), and in Section~\ref{sec:regression} we show that it recovers SFR and
H$\alpha$ luminosity better than the WGAN.

\subsection{Forward Diffusion Process (DDGAN)}

The DDGAN gradually adds Gaussian noise to a clean image $\mathbf{x}_0$ over timesteps $t = 0, \dots, T$, following a Variance-Preserving schedule,
\begin{equation}
    \mathbf{x}_t = \bar{a}_t\,\mathbf{x}_0 + \bar{\sigma}_t\,\boldsymbol{\varepsilon},
    \qquad \boldsymbol{\varepsilon} \sim \mathcal{N}(\mathbf{0}, \mathbf{I}),
\end{equation}
where $\mathbf{x}_0$, $\mathbf{x}_t$, and $\boldsymbol{\varepsilon}$ are two-channel images of size $2\times256\times256$, i.e.\ vectors with $N = 131{,}072$ elements, and $\boldsymbol{\varepsilon}$ is Gaussian noise drawn independently for each pixel with zero mean and unit variance ($\mathbf{I}$ is the $N\times N$ identity covariance matrix), $\bar{a}_t$ sets how much of the original image is retained and $\bar{\sigma}_t = \sqrt{1 - \bar{a}_t^2}$ how much noise is added, so that the total variance is preserved. Both follow from a linear noise schedule with $\beta_{\min} = 0.1$ and $\beta_{\max} = 20$; for $T = 4$ this gives $\bar{a}_t = 1.00, 0.72, 0.28, 0.06, 0.007$ for $t = 0, \dots, 4$. Applying one further noise step, $\mathbf{x}_{t+1} = a_{t+1}\,\mathbf{x}_t + \sigma_{t+1}\,\boldsymbol{\varepsilon}$, gives pairs of images at adjacent timesteps, which are the input to the discriminator. The WGAN has no forward process; its critic compares clean real and generated images directly.

\subsection{Network Architectures}
\label{subsec:architectures}

\textit{Generators.} The DDGAN generator, $\hat{\mathbf{x}}_0 = G_\theta(\mathbf{x}_{t+1}, t, \mathbf{z}, \mathbf{c})$, takes a noisy image and predicts the corresponding clean image. It is a U-Net with residual blocks and self-attention, based on the NCSN++ design \citep{song2020score}. The latent vector is mapped by a three-layer multi-layer perceptron (MLP) to a style vector, which, together with $\mathbf{c}$ and $t$, is injected at every resolution level via Adaptive Group Normalisation (AdaGN, \citealt{dhariwal2021diffusion}), which scales and shifts the normalised features of each block. A $\tanh$ output keeps the prediction in the normalised range. The WGAN generator, $\hat{\mathbf{x}} = G_\theta(\mathbf{z}, \mathbf{c})$, needs no timestep input. The latent vector and the parameter embedding are mapped by a linear layer to an $8 \times 8$ feature map, which five blocks of nearest-neighbour upsampling, convolution, group normalisation and LeakyReLU bring to $256 \times 256$. We use upsampling followed by convolution rather than transposed convolutions to avoid ``checkerboard'' artefacts. The output activation is the identity on $[0, 1]$, with a slope of 0.01 outside this range so that gradients can still flow, and generated images are clipped to $[0, 1]$.

\textit{Discriminators.} The DDGAN discriminator, $s = D_\phi([\mathbf{x}_t \,\|\, \mathbf{x}_{t+1}], t, \mathbf{c})$, takes the concatenated image pair together with $t$ and $\mathbf{c}$, so that it can account for the expected appearance of images at each stage of the diffusion. It consists of residual downsampling blocks to which the timestep and parameter embedding is added, followed by a minibatch standard deviation layer \citep{karras2017progressive} that encourages diversity in the generated images. Its output $s$ is a logit, mapped to the probability $\sigma(s)$ that the pair is real, as in a standard binary GAN discriminator. The WGAN critic, $s = D_\phi(\mathbf{x}, \mathbf{c})$, scores a single clean image, and its output is an unbounded score rather than a probability. Six strided convolutional blocks reduce the image to a $4 \times 4$ feature map, so that the receptive field spans the whole galaxy and the critic judges its full morphology rather than only local texture. Following \cite{arjovsky2017wasserstein}, the critic uses no batch normalisation, so that the score of one image never depends on the others in the batch; layer normalisation is used instead, which keeps the per-sample gradient penalty valid. The final features are averaged over the image to a 512-dimensional vector $\mathbf{h}(\mathbf{x})$, which keeps the output layer independent of the image size.

\subsection{Physical Parameter Conditioning}
\label{subsec:conditioning}
\label{subsec:wgan_conditioning}

The DDGAN uses the min--max scaled parameters (Sec.~\ref{subsec:data}). Each of its two networks embeds them with its own two-layer multilayer perceptron,
\begin{equation}
    \mathbf{e}_c = W_2\,\mathrm{SiLU}\!\bigl(W_1\,\mathbf{c} + \mathbf{b}_1\bigr) + \mathbf{b}_2,
\end{equation}
where $W_1 \in \mathbb{R}^{64\times 4}$ and $W_2 \in \mathbb{R}^{128\times 64}$ are learnable weight matrices and $\mathbf{b}_1 \in \mathbb{R}^{64}$ and $\mathbf{b}_2 \in \mathbb{R}^{128}$ learnable bias vectors, trained with the rest of the network. The SiLU (Sigmoid Linear Unit) activation, $\mathrm{SiLU}(x) = x/(1+e^{-x})$ \citep{elfwing2018sigmoid}, lets the network learn non-linear combinations of the parameters. The 128-dimensional embedding is added to the sinusoidal timestep embedding and injected into every block.

The WGAN instead scales each parameter to zero mean and unit variance, with SFR kept in linear units, so that the four parameters contribute equally to the conditioning. The statistics are computed once from the training set and stored with the model, not estimated per batch. The generator joins a 32-dimensional linear embedding of $\mathbf{c}$ to the latent vector at its input. The critic adds $\mathbf{c}$ as a projection term,
\begin{equation}
    D_\phi(\mathbf{x}, \mathbf{c}) = \mathbf{w}^{\top}\mathbf{h}(\mathbf{x}) + b + \frac{1}{\sqrt{512}}\,\big(\mathbf{e}^{D}_c\big)^{\top}\mathbf{h}(\mathbf{x}),
\end{equation}
where $\mathbf{w}$ and $b$ are the weights and bias of the final linear layer and $\mathbf{e}^{D}_c$ is a 512-dimensional linear embedding of $\mathbf{c}$. The factor $1/\sqrt{512}$ keeps both terms on the same scale. Because the condition multiplies every feature, its influence does not weaken as the image size grows, as it would if the embedding were concatenated to a flattened feature vector.

\subsection{Training Objectives}
\label{subsec:training_objective}
\label{subsec:wgan_training_objective}

For the DDGAN, a generated pair is formed by drawing $\mathbf{x}'_t \sim q(\mathbf{x}_t \mid \mathbf{x}_{t+1}, \hat{\mathbf{x}}_0)$ from the posterior of the forward process, using the generator prediction $\hat{\mathbf{x}}_0$. With $t$ drawn uniformly from $\{0, \dots, T-1\}$ for every image, the discriminator and generator minimise
\begin{align}
    \mathcal{L}_D &= \mathbb{E}\!\left[\mathrm{softplus}(-D_\phi(\mathbf{x}_t, \mathbf{x}_{t+1}))\right] + \mathbb{E}\!\left[\mathrm{softplus}(D_\phi(\mathbf{x}'_t, \mathbf{x}_{t+1}))\right] + \frac{\gamma_{\mathrm{R1}}}{2}\,\mathbb{E}\!\left[\left\| \nabla_{\mathbf{x}_t} D_\phi(\mathbf{x}_t, \mathbf{x}_{t+1}) \right\|_2^2\right], \\
    \mathcal{L}_G &= \mathbb{E}\!\left[\mathrm{softplus}(-D_\phi(\mathbf{x}'_t, \mathbf{x}_{t+1}))\right],
\end{align}
where the dependence on $t$ and $\mathbf{c}$ is omitted for brevity, and $\mathrm{softplus}(x) = \ln(1+e^{x})$, so that these are the standard binary cross-entropy GAN losses on $\sigma(s)$. The last term of $\mathcal{L}_D$ is an R1 gradient penalty \citep{mescheder2018training} on the real samples, which prevents the discriminator from becoming too sensitive to small perturbations in the real images. We use a small weight $\gamma_{\mathrm{R1}} = 0.05$, following \citet{xiao2021tackling}; this standard regulariser acts only on the discriminator and does not change the distribution the generator converges to \citep{mescheder2018training}.

For the WGAN, the critic and generator minimise
\begin{align}
    \mathcal{L}_D &= \mathbb{E}\!\left[D_\phi(\hat{\mathbf{x}})\right] - \mathbb{E}\!\left[D_\phi(\mathbf{x}_0)\right] + \lambda_{\mathrm{GP}}\, \mathbb{E}\!\left[\left(\left\| \nabla_{\tilde{\mathbf{x}}} D_\phi(\tilde{\mathbf{x}}) \right\|_2 - 1\right)^2\right] + \epsilon_{\mathrm{drift}}\, \mathbb{E}\!\left[D_\phi(\mathbf{x}_0)^2\right], \\
    \mathcal{L}_G &= -\mathbb{E}\!\left[D_\phi(\hat{\mathbf{x}})\right],
\end{align}
where $\hat{\mathbf{x}}$ is generated with the same $\mathbf{c}$ as the real images in the batch, and $\tilde{\mathbf{x}} = \alpha \mathbf{x}_0 + (1 - \alpha)\hat{\mathbf{x}}$ with $\alpha \sim \mathcal{U}(0, 1)$ drawn per image. The critic must be 1-Lipschitz \citep{arjovsky2017wasserstein}, which we enforce with the gradient penalty (third term; WGAN-GP, \citealt{gulrajani2017improved}) rather than by clipping the critic weights. The drift penalty (last term, \citealt{karras2017progressive}) gently pulls the critic's score on real images towards zero, since the Wasserstein term constrains only the difference between real and generated scores. The critic is updated $n_{\mathrm{critic}} = 5$ times per generator update, so that it stays well trained.

\subsection{Optimisation and Training Details}
\label{subsec:training}
\label{subsec:wgan_training}

The optimisers, learning-rate schedules, batch sizes and number of epochs are given in Table~\ref{tab:hyperparams}. Both the DDGAN and the WGAN are trained on a single NVIDIA A100 GPU. For the WGAN, the generator gradient norm is clipped to 1, while the critic gradient is already constrained by the gradient penalty. Its weights are initialised from a He (Kaiming) normal distribution, except for the output layers, which are drawn from a Gaussian with standard deviation 0.02, so that the critic starts with scores close to zero and the generator close to the background level. Since the WGAN generator is updated only on every fifth mini-batch, its 500 epochs correspond to 100 epochs of generator updates; the losses of both networks had stabilised by then, and we use the final checkpoint.

We use two DDGAN models with the same architecture. \textbf{Model A}, our main model, is trained on all 60{,}305 galaxies for 104 epochs, and we use this final checkpoint. Unless stated otherwise, ``DDGAN'' refers to Model A. Only 10.8\% (6{,}517) of the training galaxies have $\mathrm{SFR} \geq 6\,M_\odot\,\mathrm{yr}^{-1}$, and Model A's high-SFR continuum images are too asymmetric compared with \texttt{TNG50} (Sec.~\ref{subsec:statmorph}). To test whether this comes from the small number of such galaxies, we train \textbf{Model B} from scratch on these 6{,}517 galaxies only, with the parameters rescaled to the minimum and maximum of this subset, for 230 epochs. Model B is used only to generate the $\mathrm{SFR} \geq 6$ galaxies in Fig.~\ref{fig:generated_samples} and in the morphology tests (Sec.~\ref{subsec:statmorph} and \ref{subsec:statmorph_roman}).

  \begin{table*}[ht]
\centering
\caption{Summary of DDGAN and WGAN training and model hyperparameters.}
\label{tab:hyperparams}
\label{tab:hyperparams_wgan}
\begin{tabular}{lcc}
\hline
\textbf{Hyperparameter} & \textbf{DDGAN} & \textbf{WGAN} \\
\hline
Image size & $256 \times 256$ & $256 \times 256$ \\
Channels & 2 (H$\alpha$, continuum) & 2 (H$\alpha$, continuum) \\
Diffusion timesteps $T$ & 4 & -- \\
$\beta_{\min}$ / $\beta_{\max}$ & 0.1 / 20.0 & -- \\
Latent dimension $n_z$ & 100 & 256 \\
Base feature channels $N_f$ & 128 & 256 \\
Generator channels & $N_f \times [1, 1, 2, 2, 4, 4]$ & 256, 128, 64, 32, 16, 8 \\
ResBlocks per level & 2 & -- \\
Attention resolution & 16 & -- \\
Disc. / critic channels & 128, 256, 512 ($\times 5$) & 16, 32, 64, 128, 256, 512 \\
Param. embedding dim (G / D) & 128 / 128 & 32 / 512 \\
Trainable parameters (G / D) & $1.4 \times 10^8$ / $2.7 \times 10^7$ & $5.1 \times 10^6$ / $6.3 \times 10^6$ \\
D steps per G step & 1 & 5 \\
Gradient penalty & R1, $\gamma_{\mathrm{R1}} = 0.05$ & GP, $\lambda_{\mathrm{GP}} = 10$ \\
Drift penalty $\epsilon_{\mathrm{drift}}$ & -- & $10^{-3}$ \\
Generator gradient-norm clip & -- & 1.0 \\
Optimiser $(\beta_1, \beta_2)$ & Adam $(0.5, 0.9)$ & NAdam $(0.5, 0.9)$ \\
Learning rate $\eta_G$ / $\eta_D$ & $1.5 \times 10^{-4}$ / $10^{-4}$ (cosine to $10^{-5}$) & $10^{-4}$ ($\times 0.99$ every 10 epochs) \\
Batch size & 128 & 16 \\
Training epochs (A / B) & 104 / 230 & 500 \\
\hline
\end{tabular}
\end{table*}

  \subsection{Image Generation}
\label{subsec:inference}
\label{subsec:wgan_inference}

New images are generated for a parameter vector $\mathbf{c}$, either drawn from the training set or specified by the user. The DDGAN starts from pure Gaussian noise and runs the reverse process for $T = 4$ steps, the value \citet{xiao2021tackling} found to give the best trade-off between sample quality and speed: at each step, the generator predicts $\hat{\mathbf{x}}_0$ and the next, less noisy image is drawn from $q(\mathbf{x}_t \mid \mathbf{x}_{t+1}, \hat{\mathbf{x}}_0)$. The WGAN needs a single generator pass. The two output channels give the synthetic H$\alpha$ emission map and the corresponding continuum image.

\section{Results}
\label{sec:results}

\subsection{Generation Setup}
\label{subsec:gen_setup}
Unless stated otherwise, synthetic galaxy morphologies are produced with Model A, the DDGAN trained on all 60{,}305 galaxies (Sec.~\ref{subsec:data}), at epoch 104. For galaxies with $\mathrm{SFR} \geq 6\,M_\odot\,\mathrm{yr}^{-1}$ in Fig.~\ref{fig:generated_samples} and in the morphology tests, we use Model B (Sec.~\ref{subsec:training}). The WGAN samples come from its final checkpoint at epoch 500.

\subsection{Conditional Sampling Strategy}
\label{subsec:sampling}

Generated samples are conditioned on parameter vectors drawn randomly from the training set. Since the generator samples a new galaxy rather than reconstructing the original one, this allows a visual, qualitative comparison of simulated and generated morphologies at matched physical conditions, and a statistical comparison of the two populations, rather than a one-to-one comparison of individual galaxies. 

\subsection{Synthetic H$\alpha$ and Continuum Morphologies}
\label{subsec:morphologies}

\begin{figure*}[htbp]
\centering
\includegraphics[width=0.95\linewidth]{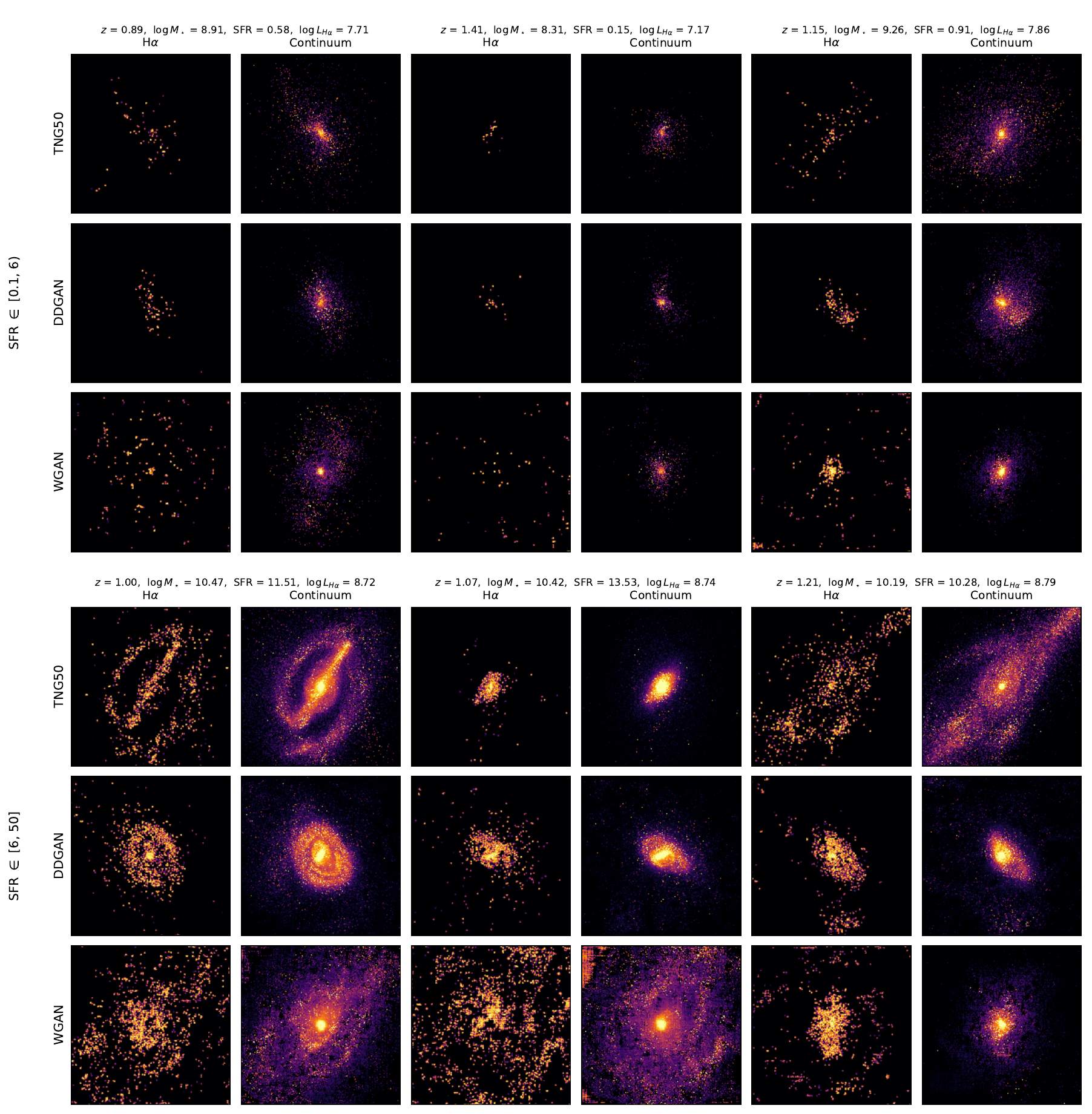}
\caption{Real \texttt{TNG50} training galaxies (\texttt{TNG50} rows) and DDGAN and WGAN samples
generated from the same conditioning parameters (DDGAN and WGAN rows), at
$256\times256$ pixel resolution, for three galaxies drawn at random
from each star-formation rate regime:
$\mathrm{SFR} \in [0.1, 6)\,M_\odot\,\mathrm{yr}^{-1}$ (top) and
$\mathrm{SFR} \geq 6\,M_\odot\,\mathrm{yr}^{-1}$ (bottom). The DDGAN samples
are generated with Model A in the top block and with Model B in the bottom
block (Sec.~\ref{subsec:training}). Each
galaxy occupies two columns, H$\alpha$ emission (left) and stellar
continuum (right), with its four parameters ($z$, $\log M_\star$, SFR,
$\log L_{\mathrm{H}\alpha}$) listed above. Each generated image is a new
sample conditioned on the real galaxy's parameters, not a
reconstruction of it. For display only, the H$\alpha$ maps are smoothed
with a Gaussian kernel ($\sigma = 0.3$ pixels) and histogram-equalized
over the pixels above $10^{-3}$ of the normalized intensity range, which
gives faint and bright emitting pixels similar brightness; the continuum
maps use an arcsinh stretch. Real and generated images are displayed
identically.}
\label{fig:generated_samples}
\end{figure*}

Figure~\ref{fig:generated_samples} compares real \texttt{TNG50} galaxies from the training set with DDGAN and WGAN samples generated at the same physical conditions. Three training galaxies were drawn at random from each of two star-formation rate regimes, $\mathrm{SFR} \in [0.1, 6)\,M_\odot\,\mathrm{yr}^{-1}$ (top block) and $\mathrm{SFR} \geq 6\,M_\odot\,\mathrm{yr}^{-1}$ (bottom block), and one image per model was generated from each galaxy's exact parameter vector ($z$, $\log M_\star$, SFR, $\log L_{\mathrm{H}\alpha}$). The lower limit of $0.1\,M_\odot\,\mathrm{yr}^{-1}$ is our sample selection cut (Sec.~\ref{subsec:data}), and the threshold of $6\,M_\odot\,\mathrm{yr}^{-1}$ separates the bulk of the training set (median SFR $\approx 0.5\,M_\odot\,\mathrm{yr}^{-1}$) from the high-SFR tail, which contains only $10.8\%$ of the galaxies. We use the same split in the morphology tests of Section~\ref{subsec:statmorph}. Because the
generator samples a new galaxy from the distribution of morphologies
consistent with these four parameters, rather than reconstructing a
particular one, the generated images are not expected to match their
real counterparts pixel by pixel: orientation, the position of
individual spiral arms and star-forming clumps, and features that the
four parameters do not constrain will differ. The comparison instead
tests whether the generated galaxies have the right size,
concentration, and H$\alpha$ structure for their physical conditions. Since individual galaxies are not expected to match, the agreement between generated and real galaxies should be assessed at the population level, which we do quantitatively in Section~\ref{sec:regression} by recovering the physical parameters from the generated images and comparing the distributions of their non-parametric morphologies with those of \texttt{TNG50}.

In the low-SFR regime the agreement is close. The real galaxies are
low-mass ($\log M_\star \approx 8.3$--$9.3$) and their continuum maps
show compact, centrally concentrated sources with a faint, extended
outer envelope; the generated galaxies reproduce both the size and
the central concentration. In both, the H$\alpha$ emission is weak
and limited to a few faint, scattered knots, consistent with the low
SFR. In the high-SFR regime the galaxies are more massive
($\log M_\star \approx 10.2$--$10.5$), and the DDGAN (Model B) continuum maps
show extended discs with a bright centre and spiral structure, while the
H$\alpha$ emission is made of many clumps spread across the disc, tracing
resolved star-forming regions. For the second galaxy, a compact system with
centrally concentrated H$\alpha$, the generated galaxy is similarly compact
with H$\alpha$ concentrated towards the centre. The other two show the limits
of conditioning on four global parameters: the real galaxies are a large
barred spiral and an apparently interacting galaxy with a long tidal
feature, whereas the generator produces a smaller, unbarred spiral and an
inclined disc with a separate group of H$\alpha$ clumps. Such features are
not determined by $z$, $\log M_\star$, SFR, and $\log L_{\mathrm{H}\alpha}$
alone, so they appear only in some of the samples for given parameters. In
all DDGAN samples, the H$\alpha$ emission lies within the stellar body
traced by the continuum, showing that the generator has learned the
spatial relation between the two channels. The WGAN reproduces the overall
size and brightness of the continuum, but its H$\alpha$ knots are spread
over the whole image, far beyond the stellar body, and its high-SFR
continuum images show grid-like artefacts at the image edges. The
statistical agreement between real and generated morphologies is
quantified in Section~\ref{subsec:statmorph}.

\subsection{Parameter-Conditioned Diversity}
\label{subsec:diversity}

\begin{figure*}[htbp]
\centering
\includegraphics[width=0.95\linewidth]{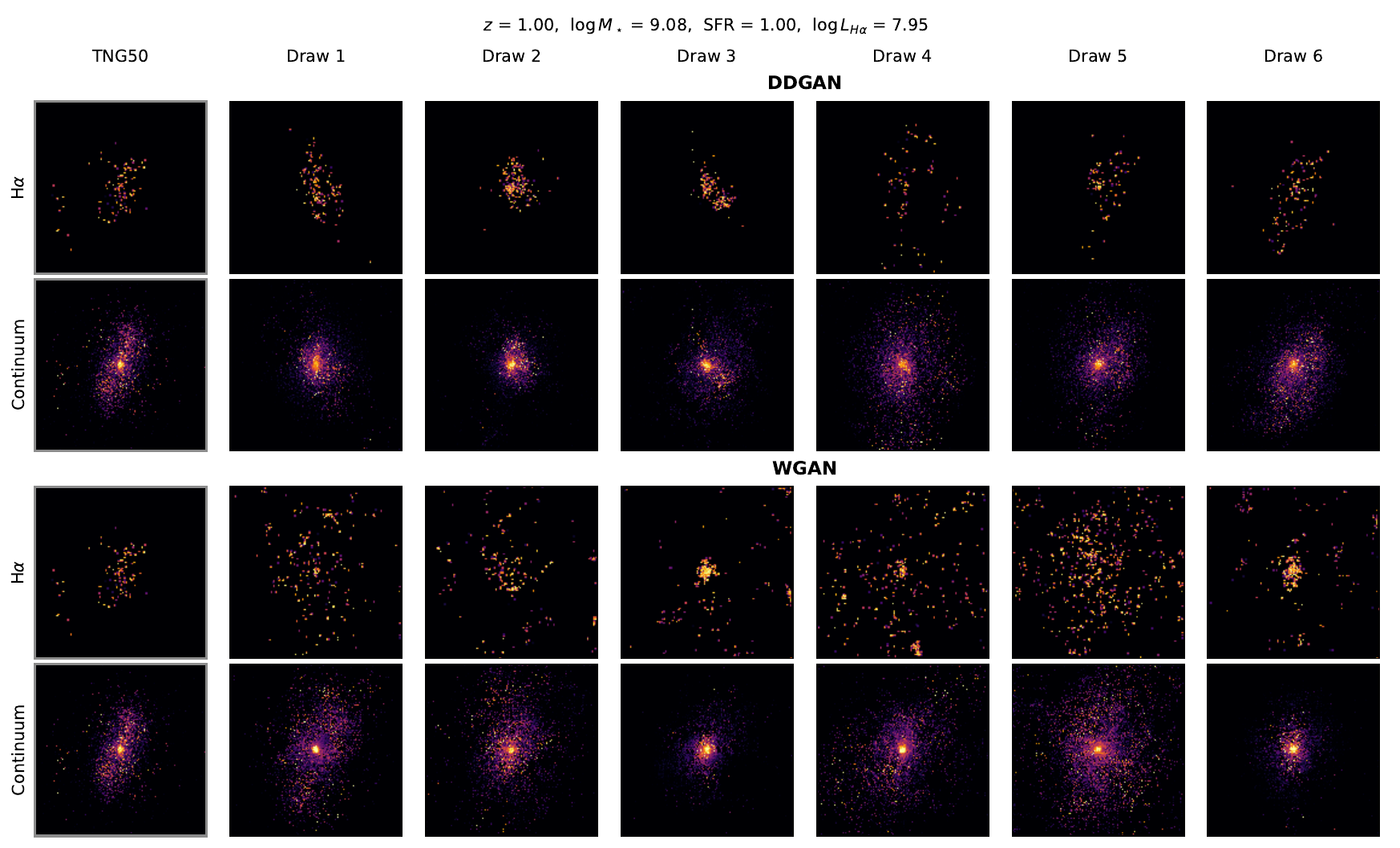}
\caption{Diversity at fixed conditioning parameters. All panels share the
parameters of one \texttt{TNG50} galaxy, listed at the top of the figure
($z = 1.00$, $\log M_\star = 9.08$, $\mathrm{SFR} = 1.00\,M_\odot\,\mathrm{yr}^{-1}$,
$\log L_{\mathrm{H}\alpha} = 7.95$). The first column shows
the real galaxy from the training set (grey frame), repeated in each block
for comparison; the other six columns show DDGAN (top block) and WGAN
(bottom block) samples generated from the same parameters, differing only
in the random noise. In each block, the top row shows the H$\alpha$
emission and the bottom row the stellar continuum. For display only, the
H$\alpha$ maps are smoothed with a Gaussian kernel ($\sigma = 0.3$ pixels)
and histogram-equalized over the pixels above $10^{-3}$ of the normalized
intensity range, which gives faint and bright emitting pixels similar
brightness; the continuum is shown with an arcsinh stretch.}
\label{fig:diversity}
\end{figure*}

A conditional generator should not return the same image every time it
is given the same parameters. Many different galaxies share the same
$z$, $\log M_\star$, SFR, and $\log L_{\mathrm{H}\alpha}$, so the
model should produce a range of morphologies for a fixed input while
keeping the properties that these parameters control. This diversity is
also what is needed for simulating slitless spectroscopic surveys: each
galaxy in a mock catalogue receives one draw, so that galaxies with the
same physical parameters have different morphologies, and therefore
different grism spectra, as in the real galaxy population. Each draw is
nevertheless reproducible, since fixing the random seed of the generator
returns exactly the same image for the same parameters. To test this, we take the parameters of a \texttt{TNG50} training galaxy with
$\mathrm{SFR} = 1.00\,M_\odot\,\mathrm{yr}^{-1}$ ($z = 1.00$,
$\log M_\star = 9.08$, $\log L_{\mathrm{H}\alpha} = 7.95$), typical of the
low-SFR regime of Figure~\ref{fig:generated_samples}, and generate six images that differ only in the random noise passed to the generator, i.e.\ the latent vector $\mathbf{z}$ of $G_\theta$ (Sec.~\ref{subsec:architectures}) and, for the DDGAN, the initial noise
image from which the denoising starts (Figure~\ref{fig:diversity}).

All six samples share the main features of the real galaxy. The
continuum is compact and centrally concentrated, with a bright core and
a faint, extended envelope of similar size in every sample, and the
H$\alpha$ emission is confined to a modest number of compact knots
around the centre, as expected for $\mathrm{SFR} \simeq 1\,M_\odot\,\mathrm{yr}^{-1}$. The details, however, change from
one sample to the next: the envelope is elongated in some samples and
rounder in others, its orientation varies, and the number and position
of the H$\alpha$ knots differ. The generator therefore does not collapse
to a single output for a given set of parameters. It keeps the
properties set by the conditioning, such as size, concentration, and
the amount of H$\alpha$ emission, and varies those that the parameters
do not determine.

\subsection{Generation Efficiency}
\label{subsec:efficiency}

A key practical advantage of the DDGAN framework is its speed at inference
time. As described in Section~\ref{subsec:ddgan}, only $T = 4$ reverse
diffusion steps are required per sample, compared to $\mathcal{O}(10^3)$
evaluations needed by standard Denoising Diffusion Probabilistic Models (DDPM; \citealt{ho2020denoising}). All inference was performed on
an NVIDIA GeForce RTX 4090 Laptop GPU (15.6\,GB VRAM, CUDA 12.6), using
the epoch-104 generator ($1.42\times10^{8}$ parameters).
Generating 1{,}000 synthetic two-channel ($256\times256$ pixel) images,
one image at a time, required $163.2$\,s in total, corresponding to
$163$\,ms per image ($\sim 6$ images per second, or
$\sim 2.2\times10^{4}$ images per hour), with a peak GPU memory
consumption of $1.4$\,GB. Generating the images in batches did not
increase the throughput on this GPU. The single-step WGAN is faster, but the DDGAN is still fast enough for
survey-scale use, while giving better galaxies (Section~\ref{sec:regression}).  This throughput makes the approach practical for large-scale
survey emulation and systematic parameter-space exploration.
\section{Quantitative Validation via Physical Parameter Regression}
\label{sec:regression}

Section~\ref{sec:results} compares real and generated galaxies by eye. A
stronger test is whether the
conditioning parameters can be recovered from a generated image's
pixels alone. We train a separate convolutional regressor on real \texttt{TNG50}
images to predict the four conditioning parameters from the images. We then
apply the same regressor, without retraining, to images generated by the
DDGAN and the WGAN. If the predicted values match the conditioning
parameters, the generator has built these properties into the structure of
the galaxy and has not only produced a realistic-looking image.
\subsection{Physical Parameter Regression}
\label{subsec:regression}
\subsubsection{Regression Ensemble Architecture and Training}
\label{subsec:regression_model}

The regressor predicts $\mathbf{c} = [z,\, \log M_\star,\, \log(\mathrm{SFR}),\,
\log L_{\mathrm{H}\alpha}]$ from the two-channel image. As in
Section~\ref{subsec:data}, $\mathrm{SFR}$ is log$_{10}$-transformed and all
four parameters are min--max normalized to $[0,1]$ using training/validation
statistics only.

The regressor (\texttt{DualBranchDenseNet}) has two branches, each built
from a DenseNet121 network \citep{huang2017densely} trained from scratch. The
first branch sees the full two-channel image and predicts $z$,
$\log M_\star$ and $\log(\mathrm{SFR})$. The second branch sees only the
H$\alpha$ channel, together with its mean pixel value, and predicts
$\log L_{\mathrm{H}\alpha}$. We separate the two because $\log L_{\mathrm{H}\alpha}$ is set directly by the total flux in the H$\alpha$ channel, whereas $z$, $\log M_\star$ and $\log(\mathrm{SFR})$ require the combined information of both channels. Although SFR and H$\alpha$ luminosity are physically correlated, since H$\alpha$ emission traces recent star formation, the first branch still has access to the H$\alpha$ channel when predicting SFR, while the stellar continuum provides the additional information needed for stellar mass. During training only,
the first branch also has a small extra output that classifies which
simulation snapshot (redshift) an image comes from, weighted by
$\lambda_z = 0.3$ in the loss. Without it, the network tends to predict the
same average redshift for every galaxy.

The regressor is trained on the same 60{,}305 \texttt{TNG50} galaxies used to train
the generators (Section~\ref{subsec:data}). Before any training, we set aside
10\% of the galaxies ($N=6{,}030$) as a fixed test set. We train four copies
of the regressor with different random seeds. Each copy
splits the remaining galaxies at random into a training set (90\%) and a
validation set (10\%). Each copy is trained for 25 epochs with the AdamW
optimiser (\citealp{loshchilov2018decoupled}; learning rate $10^{-3}$, weight decay $10^{-4}$), with the learning
rate reduced when the validation error stops improving, and with random flips
and $90^\circ$ rotations of the images. We keep the version of each copy with
the lowest validation error. The final prediction is the average of the four
copies, and their standard deviation gives an estimate of the uncertainty.

\subsubsection{Recovery from Real Images}
\label{subsec:regression_realtest}

We first test the regressor on real images that it did not see during
training. These are the 6{,}030 galaxies of the test set (top row of
Figure~\ref{fig:regression_scatter} and left columns of
Table~\ref{tab:regression_metrics}). Stellar mass, SFR and H$\alpha$
luminosity are all predicted very well, with a coefficient of determination of $R^2 = 0.970$, $0.956$ and
$0.959$ and typical errors of only 0.08--0.09\,dex. The points lie close to
the 1:1 line over the full range of each parameter. The only exception is
a small underestimate for the most massive and most strongly star-forming
galaxies, which are rare in the training set.

Redshift is much harder to predict ($R^2 = 0.343$). This is a limit of the
data and not of the regressor. The dataset contains only 13 different
redshifts, and at fixed stellar mass the median galaxy size decreases by only
$\sim$20\% from $z = 0.89$ to $z = 1.5$, much less than the scatter in size
between galaxies. An image therefore holds little information about its
redshift. In practice this is not a limitation, since in grism data the redshift
is measured from the wavelength of the H$\alpha$ line. These results on real
images are the reference for judging the generated images.

\subsubsection{Recovery from Generated Images}
\label{subsec:regression_generated}

We now apply the same regressor, without any changes, to generated images.
This tells us whether a generated galaxy really has the properties it was
asked to have. We draw 6{,}000 sets of conditioning parameters at random from
the full sample, so that they follow the same distribution as the data. For
example, 10.3\% of them have $\mathrm{SFR} \geq 6\,M_\odot\,\mathrm{yr}^{-1}$,
compared with 10.8\% in the full sample. For each set, we generate one image
with the DDGAN and one with the WGAN. This sample is chosen independently of the 6{,}030 test galaxies, but both follow the same
parameter distribution, so their $R^2$ and error values can be compared directly. A generated image has no true values, so we compare each
prediction with the conditioning parameters that were given to the generator. If the two agree, the generator has not only produced a realistic-looking galaxy image but also built in these properties. Since redshift cannot be recovered reliably even from real images (Sec.~\ref{subsec:regression_realtest}), we do not use it to judge the generators and focus on stellar mass, SFR and H$\alpha$ luminosity; the
redshift results are given for completeness.

\begin{figure*}[htbp]
\centering
\includegraphics[width=\linewidth]{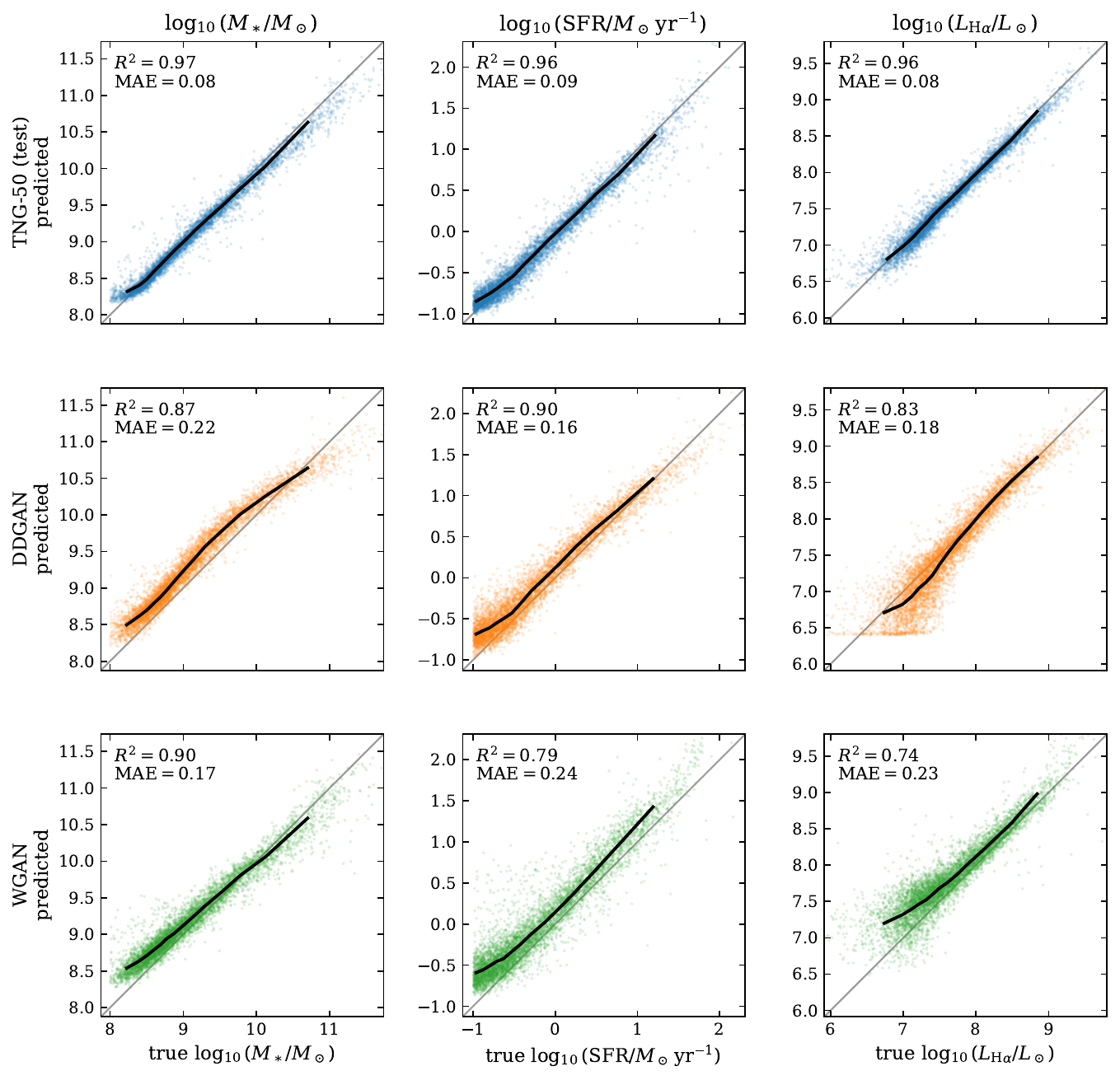}
\caption{Predicted against true or requested values of redshift, stellar
mass, SFR and H$\alpha$ luminosity (left to right). The top row shows the
6{,}030 real \texttt{TNG50} test images, compared with their true values. The middle
and bottom rows show DDGAN (epoch 104) and WGAN (epoch 500) images, generated
from the same 6{,}000 sets of conditioning parameters and compared with those
parameters. The grey line marks perfect agreement and the black line the
running mean of the predictions (not shown for redshift, which takes only a
few discrete values). Each panel gives the $R^2$ value and the mean absolute
error.}
\label{fig:regression_scatter}
\end{figure*}

The middle and bottom rows of Figure~\ref{fig:regression_scatter} and
Table~\ref{tab:regression_metrics} show the results. For the DDGAN, all three
physical parameters are predicted well, with $R^2 = 0.900$ for SFR, $0.871$
for stellar mass and $0.833$ for H$\alpha$ luminosity. The points follow the
1:1 line closely. The main difference from real images is in stellar mass.
DDGAN galaxies with $\log M_\star \lesssim 10$ are predicted about 0.2\,dex
more massive than requested, so they look slightly more massive than real
galaxies with the same parameters. In the H$\alpha$ panel, a small group of
images (about 1.5\% of the sample) all receive the same low value of
$\log L_{\mathrm{H}\alpha} \approx 6.4$, whatever their requested luminosity.
These are most likely images with almost no H$\alpha$ emission.

The WGAN does slightly better than the DDGAN for stellar mass
($R^2 = 0.904$), but clearly worse for SFR ($R^2 = 0.791$) and H$\alpha$
luminosity ($R^2 = 0.738$). Its predictions for both are too high over the
whole range, by about 0.2\,dex on average and by up to 0.5\,dex for the
faintest H$\alpha$ luminosities. WGAN galaxies therefore look more strongly
star-forming than requested. Neither generator reproduces redshift
($R^2 = -0.10$ for the DDGAN and $-0.68$ for the WGAN, i.e.\ worse than always predicting the average redshift). This is expected, since redshift is poorly constrained even for the real images (Sec.~\ref{subsec:regression_realtest}): over the narrow range $z = 0.89$--$1.5$ targeted by Roman, galaxy morphology evolves little and the angular scale is nearly constant, so the images carry almost no redshift information. The DDGAN predictions stay close to the
average redshift for all galaxies, and the WGAN predictions are in addition
shifted to higher values (average 1.28, compared with the true average of
1.15).

\begin{table*}[ht]
\centering
\caption{How well the regressor predicts each parameter for the 6{,}030 real
test images and for the 6{,}000 DDGAN (epoch 104) and WGAN (epoch 500)
images. For generated images, the predictions are compared with the
requested parameters. Errors for $\log M_\star$, $\log(\mathrm{SFR})$ and
$\log L_{\mathrm{H}\alpha}$ are in dex.}
\label{tab:regression_metrics}
\begin{tabular}{l ccc ccc ccc}
\hline
 & \multicolumn{3}{c}{\textbf{Real (test set)}} & \multicolumn{3}{c}{\textbf{DDGAN}} & \multicolumn{3}{c}{\textbf{WGAN}} \\
\textbf{Parameter} & $R^2$ & MAE & RMSE & $R^2$ & MAE & RMSE & $R^2$ & MAE & RMSE \\
\hline
$z$                          & 0.343 & 0.125 & 0.153 & $-0.103$ & 0.154 & 0.195 & $-0.678$ & 0.199 & 0.240 \\
$\log M_\star$               & 0.970 & 0.076 & 0.122 & 0.871 & 0.220 & 0.252 & 0.904 & 0.171 & 0.218 \\
$\log(\mathrm{SFR})$         & 0.956 & 0.093 & 0.137 & 0.900 & 0.163 & 0.206 & 0.791 & 0.236 & 0.297 \\
$\log L_{\mathrm{H}\alpha}$  & 0.959 & 0.079 & 0.122 & 0.833 & 0.179 & 0.246 & 0.738 & 0.230 & 0.308 \\
\hline
\end{tabular}
\end{table*}

\subsubsection{Interpretation}
\label{subsec:regression_interpretation}
Table~\ref{tab:regression_metrics} shows a clear pattern. On real images, the
regressor predicts stellar mass, SFR and H$\alpha$ luminosity well, and
redshift poorly. For the generated images, the three physical parameters are
still predicted well ($R^2 = 0.74$--$0.90$). 

The two generators have different weaknesses. The DDGAN gives the best results
for SFR and H$\alpha$ luminosity ($R^2 = 0.90$ and $0.83$). Its main problem is
that its galaxies look slightly too massive. The WGAN does slightly better for
stellar mass, but its SFR and H$\alpha$ luminosity show more scatter and are
predicted too high, so its galaxies look more strongly star-forming than
requested.

SFR and H$\alpha$ luminosity are the two properties that depend most on the
H$\alpha$ channel and on the clumpy star-forming regions in each galaxy. Since
these are central to this work, the DDGAN is the better of the two generators
here. For both models, the H$\alpha$ structure and the redshift information
are the main areas to improve in future work.

\subsection{Non-parametric Morphology Statistics (statmorph)}
\label{subsec:statmorph}

As a further, independent quantitative check, we compare the non-parametric
morphology statistics of real and generated continuum images using the
\texttt{statmorph} package \citep{rodriguez2019optical}, which implements the
standard Gini, $M_{20}$ \citep{lotz2004new} and CAS (Concentration, Asymmetry,
Smoothness; \citealt{conselice2003relationship}) statistics from a Petrosian-radius-based
segmentation of each source. Unlike the regression test of
previous subsection, which asks whether the
conditioning \emph{parameters} can be recovered from an image, this test
asks whether the generated images reproduce the same non-parametric
structural statistics as \texttt{TNG50} galaxies, independent of any conditioning
information. We repeat this comparison separately for two
star-formation-rate regimes, $\mathrm{SFR} < 6$ and $\mathrm{SFR} \geq
6\,M_\odot\,\mathrm{yr}^{-1}$, to test whether fidelity depends on how
active a galaxy is.

For each regime, we randomly draw 3{,}000 \texttt{TNG50} galaxies and process their continuum images together with the DDGAN and WGAN images generated from the same parameters. We use a subsample because \texttt{statmorph} is computationally expensive, and the same size in both regimes so that the results are directly comparable. This sample is large enough: the differences discussed below ($D \geq 0.10$) are well above the statistical noise ($D \approx 0.05$).
The DDGAN images come from Model A for $\mathrm{SFR} < 6$ and from Model B
for $\mathrm{SFR} \geq 6$ (Sec.~\ref{subsec:training}). Images below a
minimum segmentation size (15 pixels after a flux floor of $0.01$) or with a
\texttt{statmorph} quality flag worse than 1 (good/suspect) are excluded.
This leaves 1{,}451 \texttt{TNG50}, 2{,}135 DDGAN and 1{,}528 WGAN images for
$\mathrm{SFR} < 6$, and 1{,}625 \texttt{TNG50}, 2{,}155 DDGAN and 1{,}496
WGAN images for $\mathrm{SFR} \geq 6$.

\begin{figure*}[htbp]
\centering
\begin{subfigure}{0.48\linewidth}
\centering
\includegraphics[width=\linewidth]{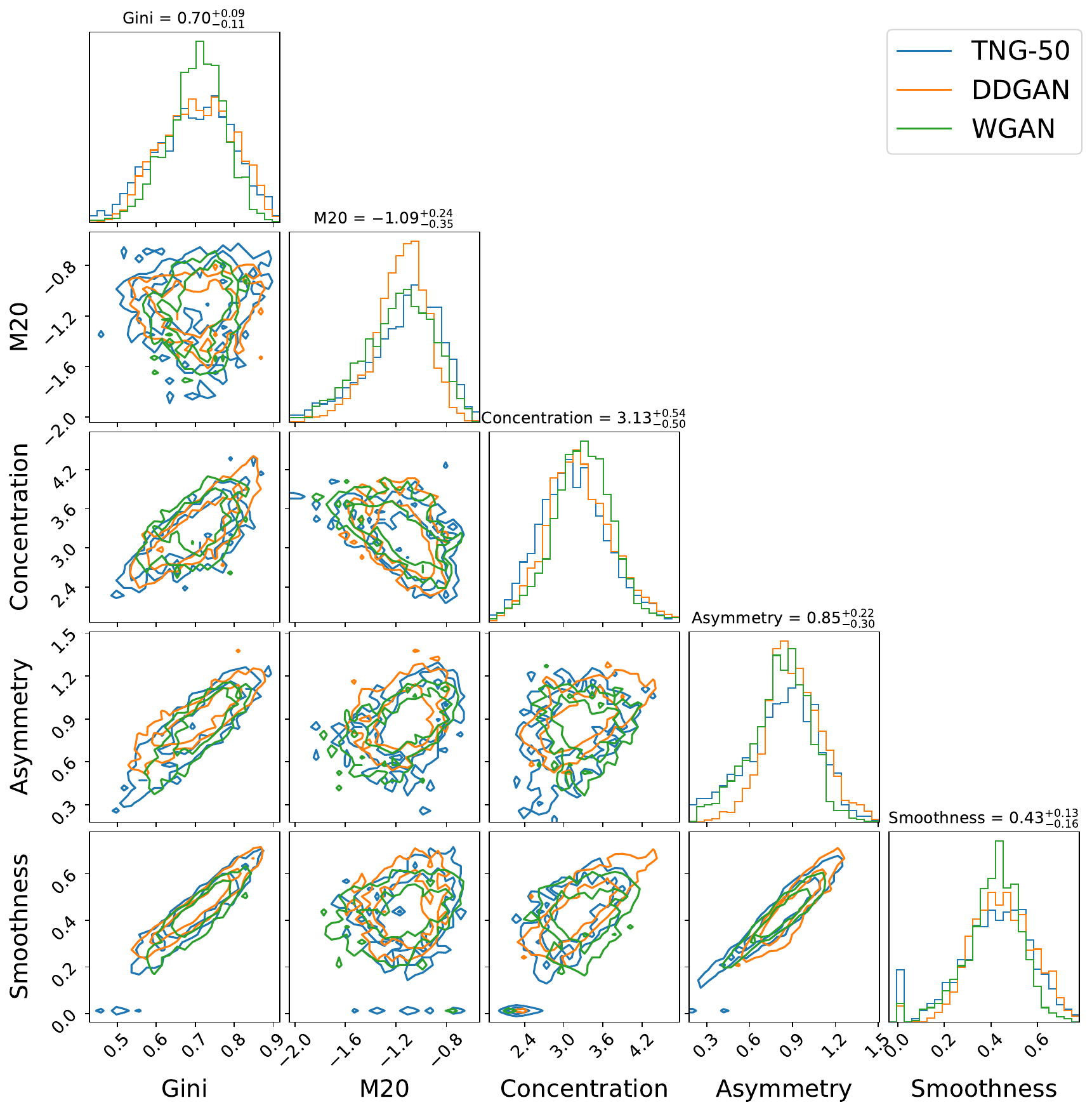}
\caption{$\mathrm{SFR} < 6\,M_\odot\,\mathrm{yr}^{-1}$ (\texttt{TNG50} $N=1{,}451$,
DDGAN $N=2{,}135$, WGAN $N=1{,}528$)}
\label{fig:statmorph_continuum_low}
\end{subfigure}
\hfill
\begin{subfigure}{0.48\linewidth}
\centering
\includegraphics[width=\linewidth]{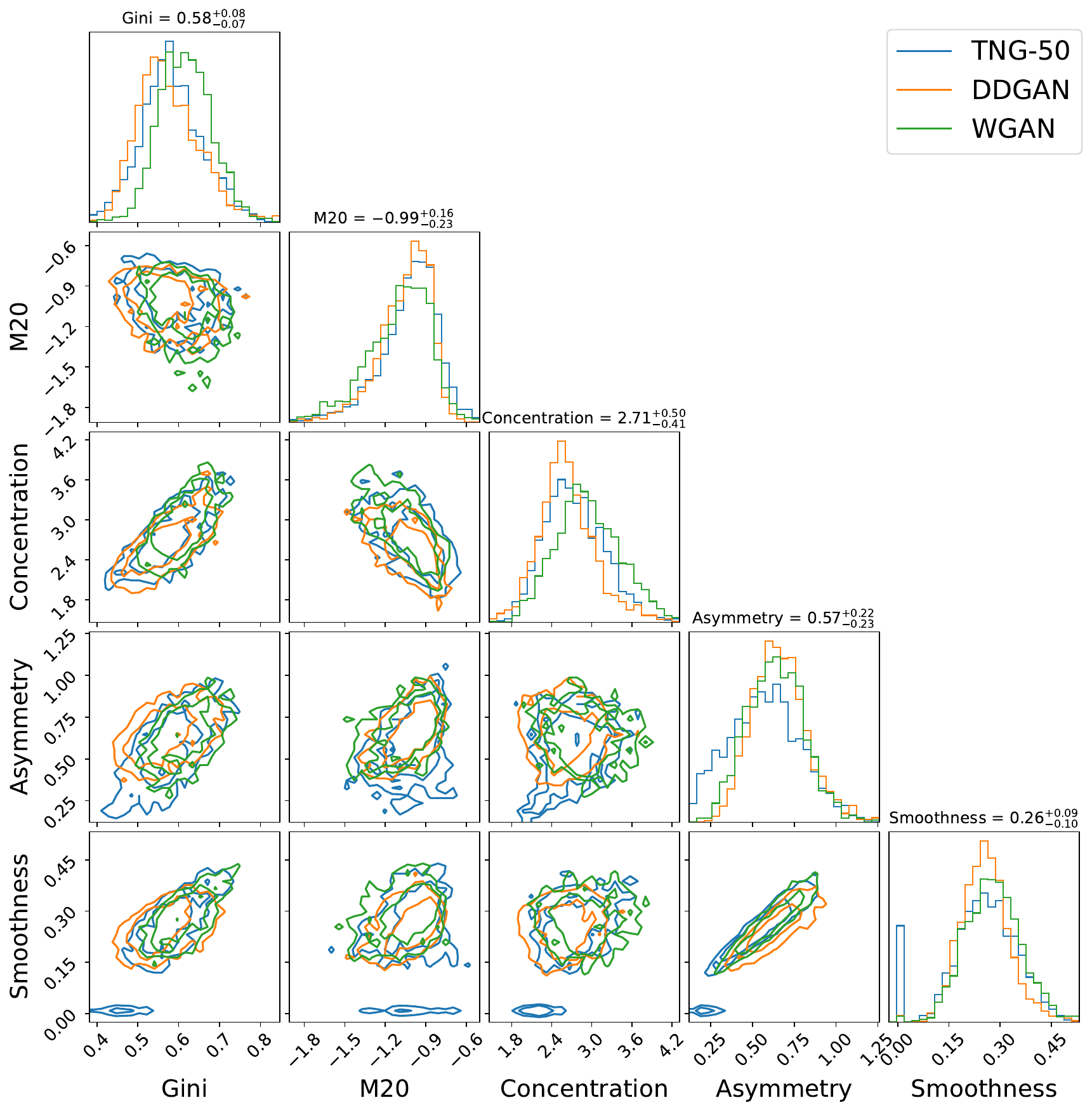}
\caption{$\mathrm{SFR} \geq 6\,M_\odot\,\mathrm{yr}^{-1}$ (\texttt{TNG50} $N=1{,}625$,
DDGAN $N=2{,}155$, WGAN $N=1{,}496$)}
\label{fig:statmorph_continuum_high}
\end{subfigure}
\caption{Non-parametric morphology statistics (Gini, $M_{20}$,
Concentration, Asymmetry, Smoothness) of the continuum channel, \texttt{TNG50},
DDGAN and WGAN, split by star-formation-rate regime. Contours
enclose 50\% and 80\% of each pairwise distribution;
diagonal panels show the marginal histograms, with the median and
16th/84th-percentile range of the \texttt{TNG50} distribution annotated above each
column. In panel (a) the few sources with $S < 0.05$ (perfectly smooth
profiles) lie outside the Smoothness axis range for clarity, and their
fractions in each sample are given above the Smoothness histogram; in
panel (b) the full Smoothness range is shown, including the group of
\texttt{TNG50} sources at $S \approx 0$. The DDGAN images come from Model A in panel (a) and from Model B in panel (b)
(Sec.~\ref{subsec:training}).}
\label{fig:statmorph_continuum}
\end{figure*}

Figure~\ref{fig:statmorph_continuum_low} shows the result for
$\mathrm{SFR} < 6$: the \texttt{TNG50} and generated distributions overlap closely
across all five statistics and their pairwise correlations, with
consistent Gini, Concentration, and Smoothness contours (two-sample
Kolmogorov--Smirnov statistic $D \leq 0.10$); the main
discrepancies are a tail of low-Asymmetry \texttt{TNG50} sources ($A \lesssim 0.6$)
that the generator under-produces, a slightly narrower generated $M_{20}$
distribution, and a small group of \texttt{TNG50} sources at the very lowest
Smoothness values (essentially perfectly smooth continuum
profiles) that the generator does not reproduce. The generated continuum sources also tend to be slightly more extended than the \texttt{TNG50} ones, most likely because of a faint outer envelope around the generated galaxies rather than larger galaxy bodies. This may explain why the most compact and smooth \texttt{TNG50} sources are missing from the generated sample, but not the under-produced low-Asymmetry tail, which consists mostly of larger \texttt{TNG50} galaxies.
The WGAN agrees with \texttt{TNG50} at a similar level in this regime
($D \leq 0.16$ for all five statistics), with slightly more concentrated
galaxies (median Concentration $3.30$ against $3.13$).
Figure~\ref{fig:statmorph_continuum_high} shows the same comparison for
$\mathrm{SFR} \geq 6$. Model A over-produces asymmetric continuum structure
in this regime (median Asymmetry $0.78$ against $0.57$ for \texttt{TNG50},
$D = 0.51$), most likely because only $10.8\%$ of the training galaxies have
$\mathrm{SFR} \geq 6\,M_\odot\,\mathrm{yr}^{-1}$ (Sec.~\ref{subsec:data}).
Model B, trained only on these galaxies, removes most of this excess: its
median Asymmetry is $0.66$ ($D = 0.22$), and its Gini, $M_{20}$ and
Smoothness distributions match those of \texttt{TNG50} closely
($D \leq 0.10$) and cover the same range. The remaining differences are a
moderate Asymmetry excess and slightly lower Concentration (median $2.59$
against $2.71$, $D = 0.13$). The WGAN also reproduces the Asymmetry of
\texttt{TNG50} galaxies well in this regime (median $0.64$, $D = 0.16$), but
its galaxies are more concentrated (median Concentration $2.91$, $D = 0.19$;
Gini $D = 0.22$). The DDGAN therefore reproduces the non-parametric continuum
morphology of \texttt{TNG50} galaxies well in both regimes, provided that the
high-SFR galaxies are well represented in the training set.

\subsubsection{Roman-like Mock Observations}
\label{subsec:statmorph_roman}

The comparison above uses the noiseless maps at their native
$0.01''$ per pixel, which are far sharper than what Roman will observe.
Asymmetry and Smoothness in particular are sensitive to small-scale
structure, so we repeat the comparison on Roman-like mock observations of
the same continuum images. Each \texttt{TNG50}, DDGAN, and WGAN image is processed
in the same way:
(i) the peak-normalised map is scaled to a total brightness in the Roman Wide Field Instrument (WFI) F158  filter, estimated
from its conditioning parameters ($z$ and $\log M_\star$), assuming a
mass-to-light ratio of 1 in solar units;
(ii) it is convolved with the Roman WFI F158 point spread function (PSF)
computed with \texttt{STPSF} (\citealt{perrin2012simulating, perrin2014updated}), the Space Telescope Science Institute's PSF simulation tool (FWHM $0.128''$, i.e.\ about 13 of our pixels);
(iii) it is binned $11 \times 11$ to the Roman pixel scale of $0.11''$,
giving $23 \times 23$ pixel stamps; and
(iv) noise is added for three exposures of 140\,s each, with Poisson noise
from the galaxy and the sky background (zodiacal light, thermal emission and
dark current, $0.556\,e^-\,\mathrm{s}^{-1}$ per pixel in total) and a read
noise of $14\,e^-$ per exposure. This gives a $5\sigma$ depth of
$25.05$\,AB mag for a source with a half-light radius of $0.3''$.
Sources are detected at $1.5\sigma$ above the background with a minimum of
5 connected pixels, and \texttt{statmorph} is run with the per-pixel noise
as the weight map. To test the mass-to-light assumption, we also shift
all galaxies by $\pm 0.5$\,mag.

\begin{figure}[htbp]
\centering
\includegraphics[width=\linewidth]{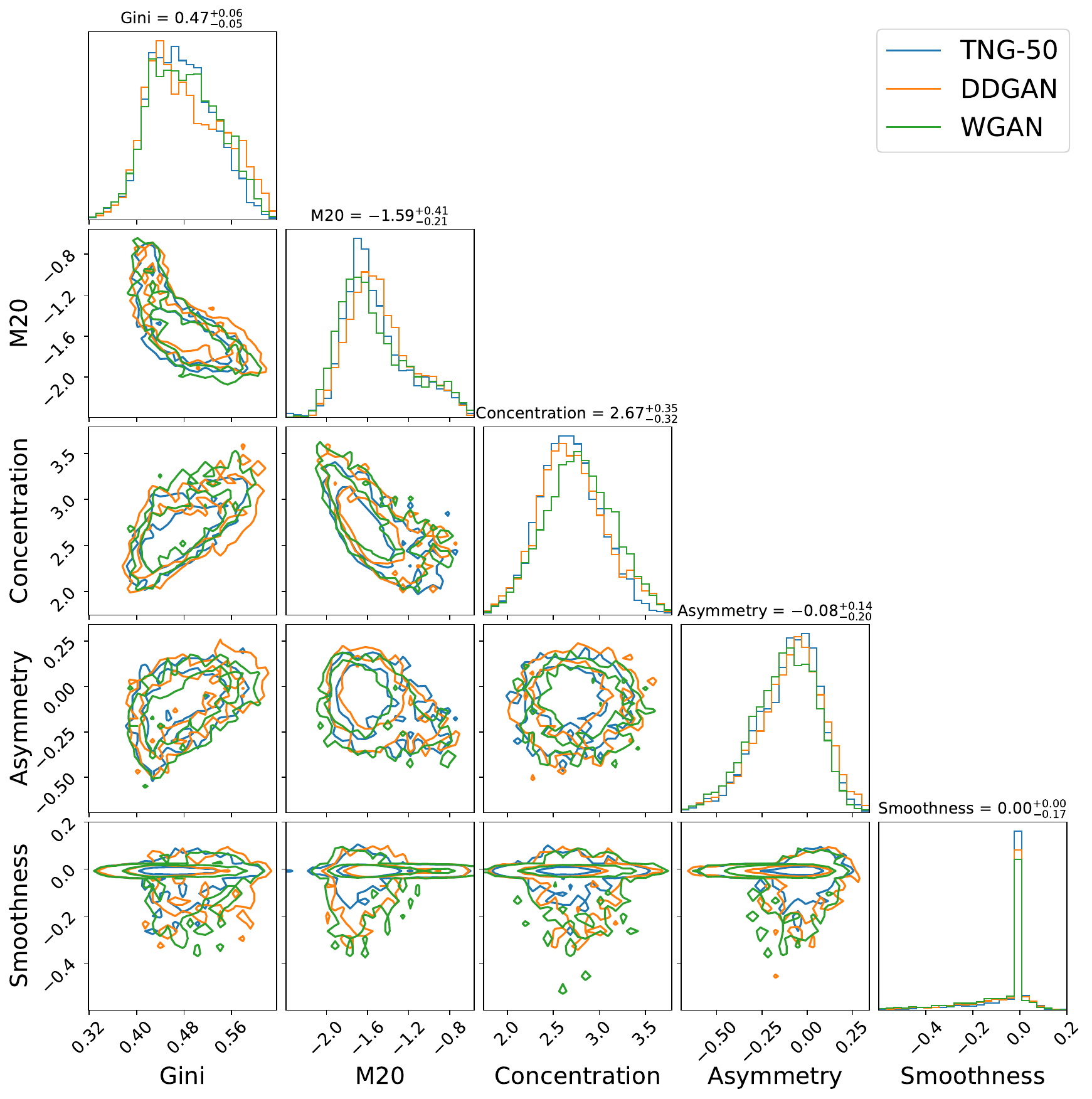}
\caption{Same as Fig.~\ref{fig:statmorph_continuum}, but for Roman-like F158
mock observations of the continuum channel (Roman PSF, $0.11''$ pixels and
noise; Sec.~\ref{subsec:statmorph_roman}), with both SFR regimes combined:
\texttt{TNG50} ($N=3{,}210$), DDGAN ($N=3{,}142$; Model A for $\mathrm{SFR} < 6$ and Model B for $\mathrm{SFR} \geq 6$) and WGAN ($N=2{,}988$). The
Asymmetry excess of the generated images seen in
Fig.~\ref{fig:statmorph_continuum_high} is no longer present at Roman
resolution.}
\label{fig:statmorph_roman}
\end{figure}

Most low-SFR galaxies are too faint to be detected in these mocks
(median $m_{\mathrm{F158}} \approx 26.1$), so only about a quarter of the
$\mathrm{SFR} < 6$ images survive, equally for all sources (697 \texttt{TNG50},
665 DDGAN and 703 WGAN images after the flag cut). For $\mathrm{SFR} \geq 6$
($m_{\mathrm{F158}} \approx 22.2$) almost all images are detected, leaving
2{,}513 \texttt{TNG50}, 2{,}477 DDGAN and 2{,}285 WGAN images. This loss matters little for grism simulations. Only $8\%$ of the $\mathrm{SFR} < 6$ training galaxies have an H$\alpha$ flux above the Roman GRS limit of $\sim 10^{-16}\,\mathrm{erg\,s^{-1}\,cm^{-2}}$ \citep{Wang_2022}, compared with $95\%$ of the $\mathrm{SFR} \geq 6$ galaxies. The galaxies whose morphology shape affects the measured spectra are therefore mostly high-SFR galaxies, and almost all of these are detected. The fainter galaxies mainly add overlapping light to the spectra of other galaxies. Figure~\ref{fig:statmorph_roman}
shows the result for the two regimes combined. Smoothness is close to zero
for almost all galaxies, since the PSF and the large pixels wash out the
small-scale structure it measures, so it is no longer informative. For
$\mathrm{SFR} \geq 6$, the DDGAN images agree with \texttt{TNG50} in all five
statistics ($D \leq 0.13$): the moderate Asymmetry excess found above
disappears (median $-0.04$ against $-0.05$, $D = 0.06$), and so does the
small Concentration deficit (median $2.72$ against $2.69$, $D = 0.07$).
For $\mathrm{SFR} < 6$ all five statistics agree with $D \leq 0.18$. The same
picture holds when all galaxies are made $0.5$\,mag brighter or fainter
($D \leq 0.21$). The WGAN images agree with \texttt{TNG50} at a similar level
($D \leq 0.18$ for all statistics in both regimes). The remaining high-SFR
Asymmetry excess found above therefore comes from structure on scales below
the Roman resolution, and for Roman-like observations the generated
continuum images are statistically close to the \texttt{TNG50} ones.

\subsubsection{Effect of Morphology on Spectrum}
A galaxy's spectrum in slitless spectroscopy data is a convolution between the morphology and the spectrum.
Therefore, in order to accurately model expected grism data, detailed morphologies are required.
The models presented in this paper provide an efficient avenue to obtain such morphologies.
Emission lines can be broadened and have different profile shapes due to the morphology of the DDGAN compared to a simple S\'ersic profile.
By visual inspection, symmetric morphologies have less of an effect on the extracted spectrum, as they do not appear as different to a simple S\'ersic profile.
However, asymmetric morphologies have a large effect.
To produce these mock extracted spectra, we generate 400 galaxies with the same parameters used in the training set: $0.89 \leq z \leq 1.5$, $8.0259 \leq \log(M_\star/M_\odot) \leq 12.2482$, $0.1013 \leq \mathrm{SFR}/(M_\odot\,\mathrm{yr}^{-1}) \leq 445.597$ and $5.9359 \leq \log(L_{\mathrm{H}\alpha}/L_\odot) \leq 9.9639$ with the DDGAN.
The output spans 0-1, and we set pixels with flux $< 0.01$ to zero, as in Section~\ref{subsec:statmorph}.

To create the mock grism data and extract the 1D spectrum, we adapt code from the Roman Galaxy Redshift Survey Project Infrastructure Team Roman Disperser (Padmanabhan et al., in prep).
The original Roman Disperser code generates galaxies as a circular exponential with half light radius $R_{eff}=0.3\arcsec$. 
It pairs them with Kinney-Calzetti Atlas \citep{Calzetti1994, Kinney1996} starburst or elliptical templates between $1.2 < z < 2.0$, and randomly assigns an F158 AB magnitude between 18–23.
We adapt the code to use the generated morphology, and assign every generated galaxy the \texttt{starb1} starburst template. 
The H$\alpha$ channel map is assigned the H$\alpha$ flux from the emission line, and the continuum channel map is assigned the rest of the spectrum (all other emission lines and underlying continuum, including continuum through H$\alpha$).
We then use the redshift that was input to the DDGAN network for each galaxy to redshift the spectrum, and then randomly assign an F158 AB magnitude between 18–23. 
The galaxies are all rebinned to the 0.0275\arcsec per pixel resolution from the $4\times$ oversampling derived from the PSF payload, as in the Roman Disperser tutorials. 
We calculate the $R_{eff}$ for each DDGAN galaxy with a circular aperture centered on the continuum image center, and use the resulting $R_{eff}$ to compute the S\'ersic. 
We zero-pad the DDGAN galaxies with 16 oversampled pixels to avoid edge effects of the Jacobian warp in the Roman Disperser code due to DDGAN galaxies containing flux on the edges of the images.
To extract the spectra, we follow the boxcar extraction method from the Roman Disperser code: summing 25 pixels perpendicular to the dispersion axis along the spectral trace.
Therefore, the only difference in the output spectra for comparison is due to the morphology - either a DDGAN generated morphology, or a circular exponential with the  $R_{eff}$ calculated from the DDGAN galaxy.
We do not add any sky background, contamination from other sources, or any other detector effects.

\begin{figure*}
    \includegraphics[width = 0.9\textwidth]{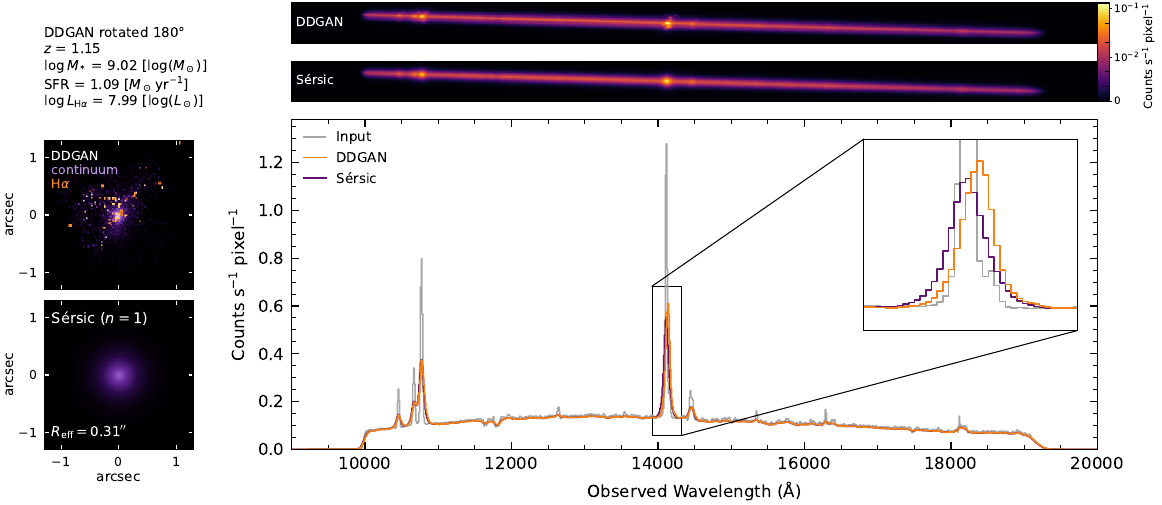}
    \includegraphics[width = 0.9\textwidth]{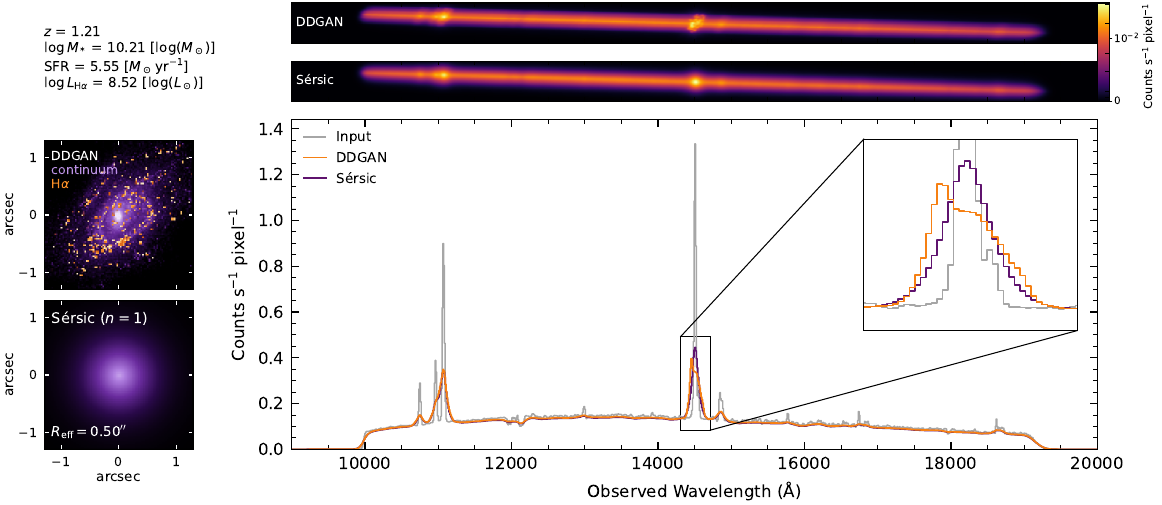}
    \includegraphics[width = 0.9\textwidth]{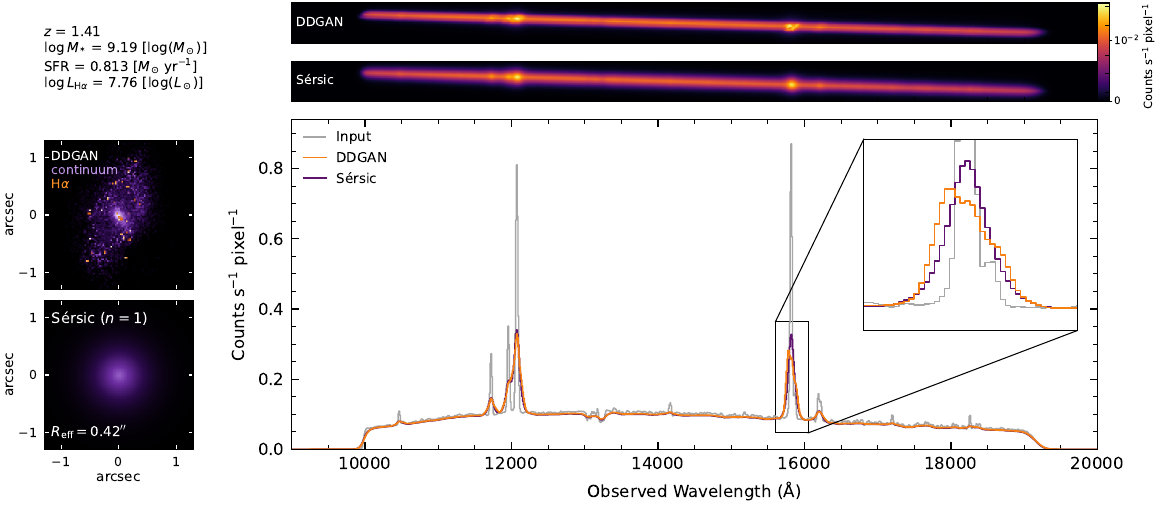}
    \caption{DDGAN galaxies run through the Roman GRS-PIT Roman Disperser to produce grism spectra and their extracted spectra compared to S\'ersic profiles of the same $R_{eff}$. In both panels the parameters used to generate the DDGAN morphology are in the upper left, the two morphologies can be seen on the lefthand side (H$\alpha$ with smoothing for visibility), the simulated grism spectra across the top, and the extracted spectrum in the main panel (input spectrum in black, S\'ersic in purple and DDGAN in orange). We show here a galaxy that has tidal features (\emph{top}), and disk galaxies with higher (\emph{middle}), and lower (\emph{bottom}) SFRs. All have SFR $< 6\,M_\odot\,\mathrm{yr}^{-1}$. The inset of the spectrum near the H$\alpha$ emission line highlights the different shapes (especially asymmetric broadening) of the emission lines due solely to DDGAN morphology. }
    \label{fig:extracted}
\end{figure*}

We show in Figure~\ref{fig:extracted} how morphology alone can produce obvious differences in spectra when compared to an n=1 S\'ersic profile with the same $R_{eff}$.
We see that the detailed morphology can lead to broader emission lines. 
The shape of the emission line in all three examples is fundamentally different than that of the S\'ersic. 
We can see that the peak line fluxes also slightly disagree between the two morphologies, as the light is spread across a different number of pixels.
Additionally, because the S\'ersic is smooth and centered, its emission lines all appear symmetric about the central wavelength of the emission line, while the DDGAN morphology often leads to offsets. 
The DDGAN reproduces clumpy, and/or asymmetric morphologies, which can lead to wider or asymmetric emission lines about the true wavelength (see tidal and spiral structures in Figure~\ref{fig:extracted}).
They can appear to shift the spectrum as the light is emitted unevenly across the galaxy.
Therefore, when creating models to interpret slitless spectra from upcoming observations, we need to take into account clumpy, asymmetric morphologies.

\section{Conclusion}
\label{sec:conclusion}


We have presented a conditional Denoising Diffusion GAN (DDGAN) for the
fast generation of synthetic galaxy morphologies, conditioned on four
physical parameters: redshift $z$, stellar mass $\log M_\star$,
star-formation rate (SFR), and H$\alpha$ luminosity
$\log L_{\mathrm{H}\alpha}$. Trained on 60{,}305 \texttt{TNG50} galaxies, the
model generates paired H$\alpha$ emission and stellar continuum maps at
$256\times256$ pixel resolution. We also trained a Wasserstein GAN (WGAN) on the same
task as a non-diffusion baseline.

When real \texttt{TNG50} galaxies are compared with DDGAN samples generated from
the same parameters, the generated galaxies have the right overall
appearance for their physical conditions. Low-SFR galaxies are compact
and centrally concentrated, with only a few faint H$\alpha$ knots, while
high-SFR galaxies are extended discs with a bright centre, spiral structure, and
many H$\alpha$ clumps across the disc. In all DDGAN samples the H$\alpha$
emission lies within the stellar body traced by the continuum, whereas the
WGAN spreads H$\alpha$ knots far beyond it. Features such as bars and tidal
tails are not fixed by the four parameters, so a generated galaxy does not
necessarily show the same feature as the real galaxy with those parameters. For a fixed set of parameters, the generator produces a range of different galaxies that share the same size, concentration, and amount of H$\alpha$ emission, so it does not collapse to a single output.

A regression network trained on real \texttt{TNG50} images recovers stellar mass,
SFR, and H$\alpha$ luminosity from the images alone ($R^2 = 0.96$--$0.97$),
but not redshift ($R^2 = 0.34$), because the galaxy images change very
little over $0.89 \leq z \leq 1.5$. Applied without changes to generated
images, the same network recovers the requested parameters well for the
DDGAN ($R^2 = 0.87$, $0.90$, and $0.83$ for stellar mass, SFR, and
H$\alpha$ luminosity). DDGAN galaxies with $\log M_\star \lesssim 10$
look about 0.2\,dex more massive than requested. The WGAN recovers stellar
mass slightly better ($R^2 = 0.90$) but SFR and H$\alpha$ luminosity
clearly worse ($R^2 = 0.79$ and $0.74$), and its galaxies look more
strongly star-forming than requested. Neither generator reproduces
redshift. Since SFR and H$\alpha$ luminosity are central to this work,
the DDGAN is the better of the two models.

The non-parametric morphology statistics (Gini, $M_{20}$, Concentration,
Asymmetry, and Smoothness) of the DDGAN continuum images agree closely
with those of \texttt{TNG50} galaxies for $\mathrm{SFR} < 6\,M_\odot\,\mathrm{yr}^{-1}$.
For $\mathrm{SFR} \geq 6\,M_\odot\,\mathrm{yr}^{-1}$, the model trained on
all galaxies produces too asymmetric continuum images (median Asymmetry
$0.78$ against $0.57$), because only $10.8\%$ of the training galaxies are
in this regime. A second DDGAN trained only on these galaxies removes most of
this excess (median Asymmetry $0.66$) and matches the other statistics of
\texttt{TNG50} galaxies closely. In Roman-like mock observations, with the
Roman PSF, pixel scale, and noise, the remaining excess disappears and all
five statistics agree with those of \texttt{TNG50} galaxies in both
SFR regimes. We also showed that the detailed DDGAN morphologies
change the shape and width of emission lines in simulated Roman grism
spectra compared with a smooth S\'ersic profile of the same size, so
realistic morphologies matter when modelling slitless spectra.

A key practical advantage of the DDGAN is its speed. With only $T = 4$
reverse diffusion steps, generating one $256\times256$ two-channel image
takes $163$\,ms on a single NVIDIA RTX 4090 Laptop GPU ($\sim 6$ images
per second, or $\sim 2.2\times10^{4}$ images per hour), using $1.4$\,GB
of GPU memory. This makes large-scale survey emulation and systematic
exploration of the parameter space practical.

Future work could replace the two DDGANs with a single model that performs
well across the full SFR range, for example by oversampling or reweighting
high-SFR galaxies during training, and could improve how well the H$\alpha$ structure and
redshift information are reproduced. The framework could also be
extended to additional observational bands or a broader set of physical
parameters.

\begin{acknowledgments}
This work was supported by NASA grant 80NSSC24M0021 for the Project Infrastructure for the Roman Galaxy Redshift Survey. KBM also acknowledges partial support from the US National Science Foundation grant IIS 2006894. The authors acknowledge the Minnesota Supercomputing Institute (MSI) at the University of Minnesota for providing resources that contributed to the research results reported within this paper. 
\end{acknowledgments}

\begin{contribution}

BCN implemented the DDGAN model and wrote the corresponding sections of the manuscript.
KBM contributed to the conception of the project, implemented the WGAN model, and wrote the corresponding sections of the manuscript.
HK created the TNG dataset used in this work, and wrote the corresponding section of the manuscript.
AS contributed the analysis of the effect of galaxy morphology on the spectra, and wrote the corresponding section of the manuscript.
CS and SS acquired the funding, contributed to the development of the research ideas, and reviewed the manuscript. YW reviewed the manuscript and provided comments. 

\end{contribution}

\software{Astropy \citep{astropy2013astropy}, corner.py \citep{foreman2016corner}, PyTorch \citep{paszke2019pytorch}, NumPy \citep{harris2020array}, Matplotlib \citep{hunter2007matplotlib}, photutils \citep{bradley2020astropy}, SciPy \citep{virtanen2020scipy}, statmorph\citep{rodriguez2019optical}.}

\section*{Declaration of generative AI and AI-assisted technologies in the manuscript preparation process}
During the preparation of this work the authors used Claude (Anthropic) to improve language and readability. After using this tool, the authors reviewed and edited the content as needed and take full responsibility for the content of the publication.

\bibliography{sample701}{}
\bibliographystyle{aasjournalv7}



\end{document}